%% file: main_text.tex
\documentclass[resetfootnote,trackchanges, twocolumn, twocolappendix]{aastex7}
\usepackage{graphicx}
\usepackage{array}
\newcolumntype{L}[1]{>{\arraybackslash}p{#1cm}}
\usepackage{multirow}

\usepackage{float}
\usepackage{amsmath}
\usepackage{verbatim}
\usepackage{subcaption}
\usepackage{caption}
\usepackage{float}

\shorttitle{\textit{The Stellar Populations of Globular Clusters in Nearby Late-Type Galaxies}}
\shortauthors{\textit{P. Floriano, A. L. Chies-Santos \& C. Bonatto et al.}}

\begin{document}

\title{J-PLUS: Time Capsules Buried in Neighboring Gardens - II. The Stellar Populations of Globular Clusters in Nearby Late-Type Galaxies}

\suppressAffiliations

\author[orcid=0009-0008-4034-7670]{Pedro Floriano}
\affiliation{Departamento de Astronomia, Instituto de Física, Universidade Federal do Rio Grande do Sul (UFRGS), Porto Alegre, RS 90040-060, Brazil}
\email[show]{pedro.floriano@ufrgs.br}  

\author[orcid=0000-0003-3220-0165]{Ana L. Chies-Santos}
\affiliation{Departamento de Astronomia, Instituto de Física, Universidade Federal do Rio Grande do Sul (UFRGS), Porto Alegre, RS 90040-060, Brazil}
\email[show]{ana.chies@ufrgs.br}

\author[orcid=0000-0002-4102-1751]{Charles J. Bonatto}
\affiliation{Departamento de Astronomia, Instituto de Física, Universidade Federal do Rio Grande do Sul (UFRGS), Porto Alegre, RS 90040-060, Brazil}
\email[show]{\\charles.bonatto@ufrgs.br}

\author[orcid=0009-0005-7299-4168]{Pedro dos Santos-Lopes} 
\affiliation{Departamento de Astronomia, Instituto de Física, Universidade Federal do Rio Grande do Sul (UFRGS), Porto Alegre, RS 90040-060, Brazil}
\email{lopes.pedro@ufrgs.br}

\author[0000-0003-1846-4826]{Paula R. T. Coelho}
\affiliation{Universidade de São Paulo, Instituto de Astronomia, Geofísica e Ciências Atmosféricas, 05508-090 São Paulo, Brazil}
\email{pcoelho@usp.br}

\author[orcid=0000-0003-0812-9928]{Juan P. Caso}
\affiliation{Facultad de Ciencias Astronómicas y Geofísicas de la Universidad Nacional de La Plata, and Instituto de Astrofísica de La Plata, Paseo del Bosque S/N,B1900FWA La Plata, Argentina}
\affiliation{Consejo Nacional de Investigaciones Científicas y Técnicas, Godoy Cruz 2290, C1425FQB, Ciudad Autónoma de Buenos Aires, Argentina}
\email{jpceda@gmail.com}

\author[0000-0002-8139-7278]{Thayse A. Pacheco}
\affiliation{Departamento de Astronomia, Instituto de Física, Universidade Federal do Rio Grande do Sul (UFRGS), Porto Alegre, RS 90040-060, Brazil}
\affiliation{Observatoire astronomique de Strasbourg, Université de Strasbourg, 11 rue de l'Université, 67000 Strasbourg, France}
\email{thayse.pacheco@gmail.com}

\author[orcid=0009-0001-0407-8134,sname=Schweder-Souza]{Nicholas Schweder-Souza}
\affiliation{Departamento Acadêmico de Física, Universidade Tecnológica Federal do Paraná, Av. Sete de Setembro 3165, Curitiba, Brazil}
\email{nicholassouza@alunos.utfpr.edu.br} 

\author[0000-0003-3372-3638]{Niranjana P.}
\affiliation{Departamento de Astronomia, Instituto de Física, Universidade Federal do Rio Grande do Sul (UFRGS), Porto Alegre, RS 90040-060, Brazil}
\email{niranjanapbhasri@gmail.com}

\author[0000-0002-9891-8017]{L. A. Guti\'{e}rrez-Soto}
\affiliation{Departamento de Astronomia, Instituto de Física, Universidade Federal do Rio Grande do Sul (UFRGS), Porto Alegre, RS 90040-060, Brazil}
\email{gsoto.angel@gmail.com}

\author[0000-0002-1261-1015]{Marco A Canossa-Gosteinski}
\affiliation{Kapteyn Astronomical Institute, University of Groningen, Landleven 12, NL-9747 AD Groningen, the Netherlands}
\email{canossa.marco@gmail.com}

\author[0000-0001-6987-1531]{Eduardo Machado-Pereira}
\affiliation{Centro de Estudios de Física del Cosmos de Aragón (CEFCA), 1 Plaza San Juan, 44001 Teruel, Spain}
\affiliation{Departamento de Astronomia, Instituto de Física, Universidade Federal do Rio Grande do Sul (UFRGS), Porto Alegre, RS 90040-060, Brazil}
\email{eduardompereira93@gmail.com}

\author[0000-0001-7207-4584]{Rafael S. de Souza}
\affiliation{Centre for Astrophysics Research, University of Hertfordshire, College Lane, Hatfield, AL10 9AB, UK}
\affiliation{Departamento de Astronomia, Instituto de Física, Universidade Federal do Rio Grande do Sul (UFRGS), Porto Alegre, RS 90040-060, Brazil}
\affiliation{Department of Physics \& Astronomy, University of North Carolina at Chapel Hill, NC 27599-3255, USA}
\email{r.da-silva-de-souza@herts.ac.uk}

\author{Helena Domínguez Sánchez}
\affiliation{Unidad Asociada CEFCA–IAA, CEFCA, Unidad Asociada al CSIC por el IAA y el IFCA, Plaza San Juan 1, 44001 Teruel, Spain}
\affiliation{Instituto de Física de Cantabria (IFCA), CSIC-Univ. de Cantabria, Avda. los Castros, s/n, 39005 Santander, Spain}
\email{helenad@ifca.es}

\author{C. López-Sanjuan}
\affiliation{Centro de Estudios de Física del Cosmos de Aragón (CEFCA), 1 Plaza San Juan, 44001 Teruel, Spain}
\affiliation{Unidad Asociada CEFCA–IAA, CEFCA, Unidad Asociada al CSIC por el IAA y el IFCA, Plaza San Juan 1, 44001 Teruel, Spain}
\email{clsj@cefca.es}

\author{H. Vázquez Ramió}
\affiliation{Centro de Estudios de Física del Cosmos de Aragón (CEFCA), 1 Plaza San Juan, 44001 Teruel, Spain}
\affiliation{Unidad Asociada CEFCA–IAA, CEFCA, Unidad Asociada al CSIC por el IAA y el IFCA, Plaza San Juan 1, 44001 Teruel, Spain}
\email{hvr@cefca.es}

\author{A. J. Cenarro}
\affiliation{Centro de Estudios de Física del Cosmos de Aragón (CEFCA), 1 Plaza San Juan, 44001 Teruel, Spain}
\affiliation{Unidad Asociada CEFCA–IAA, CEFCA, Unidad Asociada al CSIC por el IAA y el IFCA, Plaza San Juan 1, 44001 Teruel, Spain}
\email{cenarro@cefca.es}

\author{A. Marín-Franch}
\affiliation{Centro de Estudios de Física del Cosmos de Aragón (CEFCA), 1 Plaza San Juan, 44001 Teruel, Spain}
\affiliation{Unidad Asociada CEFCA–IAA, CEFCA, Unidad Asociada al CSIC por el IAA y el IFCA, Plaza San Juan 1, 44001 Teruel, Spain}
\email{amarin@cefca.es}

\author{R. E. Angulo}
\affiliation{Donostia International Physics Centre (DIPC), Paseo Manuel de Lardizabal 4, 20018 Donostia-San Sebastián, Spain}
\affiliation{IKERBASQUE, Basque Foundation for Science, 48013, Bilbao, Spain}
\email{reangulo@gmail.com}

\author{A. Ederoclite}
\affiliation{Centro de Estudios de Física del Cosmos de Aragón (CEFCA), 1 Plaza San Juan, 44001 Teruel, Spain}
\email{aederocl.astro@gmail.com}

\author{D. Cristóbal-Hornillos}
\affiliation{Centro de Estudios de Física del Cosmos de Aragón (CEFCA), 1 Plaza San Juan, 44001 Teruel, Spain}
\email{dchornillos@gmail.com}

\author{R. A. Dupke}
\affiliation{Observatório Nacional - MCTI (ON), Rua Gal. José Cristino 77, São Cristóvão, 20921-400 Rio de Janeiro, Brazil}
\affiliation{University of Michigan, Department of Astronomy, 1085 South University Ave., Ann Arbor, MI 48109, USA}
\affiliation{University of Alabama, Department of Physics and Astronomy, Gallalee Hall, Tuscaloosa, AL 35401, USA}
\email{rdupke@gmail.com}

\author{C. Hernández-Monteagudo}
\affiliation{Instituto de Astrofísica de Canarias, La Laguna, 38205, Tenerife, Spain}
\affiliation{Departamento de Astrofísica, Universidad de La Laguna, 38206, Tenerife, Spain}
\email{carloshernandezmonteagudo@gmail.com}

\author{M. Moles}
\affiliation{Centro de Estudios de Física del Cosmos de Aragón (CEFCA), 1 Plaza San Juan, 44001 Teruel, Spain}
\email{moles@cefca.es}

\author{L. Sodré Jr.}
\affiliation{Universidade de São Paulo, Instituto de Astronomia, Geofísica e Ciências Atmosféricas, 05508-090 São Paulo, Brazil}
\email{laerte.sodre@iag.usp.br}

\author{J. Varela}
\affiliation{Centro de Estudios de Física del Cosmos de Aragón (CEFCA), 1 Plaza San Juan, 44001 Teruel, Spain}
\email{jvarela@cefca.es}

\begin{abstract}
Globular Clusters (GCs) are fossil records of the early stages of galaxy formation, preserving information on assembly, chemical enrichment, and accretion events. We investigate the stellar populations of GC candidates in the nearby ($\sim$5 Mpc) late-type galaxies M81-Triplet (M81/M82/NGC3077), NGC 2403, NGC 4449, NGC 4236, and NGC 4244 using J-PLUS multi-wavelength photometry, complemented by high-resolution Euclid and JWST imaging, when available. Ages and metallicities are derived through SED fitting with CIGALE, implementing the X-Shooter Library (XSL) stellar population models. We find that most GC candidates ($\approx 71\%$) are old ($\gtrsim10$ Gyr), while lower-mass host galaxies show a population of intermediate-age clusters (2–8 Gyr) with metallicities in the range $-1.40 \lesssim$ [Fe/H] $\lesssim 0.24$. For NGC 2403, the combination of J-PLUS and Euclid data allows us to examine the impact of filter selection on metallicity estimates. Broad-band filters are primarily sensitive to the metal-poor tail of the distribution, whereas narrow-band filters preferentially trace the metal-rich end. In the M81-Triplet, the GC metallicity exhibits a bimodal distribution at [Fe/H] $\approx -1.6$ and $-0.6$. Confirmed GCs yield results consistent with previous spectroscopic studies, validating our methodology. We also find that NGC 4244 hosts the most metal-rich GC population, with a median [Fe/H] of $\approx-0.47$, followed by NGC 4236 ($\approx-0.55$) and NGC 4449 ($\approx-0.58$). These results demonstrate the power of multi-band photometric surveys for GC stellar population studies and highlight the potential of upcoming surveys to expand analyses of GC systems.
\end{abstract}




\section{Introduction} 
Globular clusters (GCs) are among the oldest stellar systems in the Universe, with ages typically $\gtrsim10$ Gyr \citep{chaboyer1996lower, larsen2001g1, strader2005extragalactic, dotter2011globular, chies2011optical, vandenberg2013ages}, and masses in the range $\sim 10^{4}$–$10^{6}$ M$_\odot$ \citep[e.g.,][]{brodie2006extragalactic, beasley2020globular}. These swarms of thousands to millions of stars are bound by their collective gravity and distributed in a roughly spherical shape. 
GCs in their late stages are considered very stable dynamically \citep[e.g.,][]{brodie2006extragalactic, chies2011optical, beasley2020globular}, which makes them powerful tracers of galaxy formation and assembly, including star formation histories and chemical enrichment \citep {searle1978compositions, peng2006acs, sesto2018young}.
GC systems (GCSs), therefore, encode key information about the earliest stages of galaxy evolution.

However, the precise GC formation processes have not yet been fully established \citep{faisst2022those}.
Recent observations of high-redshift galaxies, particularly at cosmic noon ($z \sim 2-3$), have revealed the presence of massive, strong star-forming regions known as clumps \citep{kalita2025near}. These turbulent, gas-rich features, with typical masses of $10^{8}-10^{9} M_{\odot}$ and sizes $\sim 1$ kpc, could provide the ideal conditions for the formation of dense stellar systems such as GCs \citep{shapiro2010star}.
Additionally, the study of Young Massive Clusters (YMCs) in lensed galaxies at 
$z=1-10$ \citep{claeyssens2023star, adamo2024bound, fujimoto2025primordial} reveals that many of these structures exhibit properties resembling those of young GCs, including similar mass and morphology \citep{larsen1999young}, 
making them promising candidates for proto-globular clusters. However, a key uncertainty is whether these systems can survive the disruptive conditions of their natal environments and remain gravitationally bound long enough to evolve into present-day GCs. 
Despite this, these results reinforce the interpretation that present-day GCs are the long-lived survivors of YMC populations formed during the peak of cosmic star formation \citep{pfeffer2018mosaics, reina2019formation}.
Thus, understanding the present-day physical properties and evolution of GCs is intrinsically linked to characterizing what survived of the intense, clumpy star formation epoch of the early Universe.

Besides GCSs in the Milky Way, the Local Group and other exceptions (e.g., \citealt{gonzalez2017relation, gonzalez2019spectroscopy, caso2023globular}), 
GC populations have been extensively studied in the context of early-type galaxies (ETGs), while those in late-type galaxies (LTGs) remain comparatively less explored \citep{forbes2017large, beasley2020globular}. In ETGs, GCs are usually found in larger numbers ($10^{2}-10^{5}$), where they are more easily detectable, given that ETGs have a relatively smooth background, which helps GC detection and extraction.  \citep{chies2022j}.
GC system assembly involves multiple mechanisms, including \textit{in-situ} formation during early epochs, accretion of satellite systems, and, particularly in LTGs, ongoing formation in star-forming regions \citep{ashman2003globular}. Therefore, understanding these populations can reveal the history of formation processes such as mergers \citep{forbes2011evidence}. 

Kinematic studies \citep{cortesi2015sluggs, zanatta2018chromodynamical, chen2025two} further reveal that the presence of radial metallicity gradients in galaxies suggests that red (metal-rich) GCs largely represent the \textit{in-situ} component, while blue (metal-poor) GCs, often located at larger galactocentric radii, are more likely to have been accreted through merging processes \citep{cote1998formation, brodie2006extragalactic, kluge2023trail}. Moreover, further kinematic studies of GCSs indicate that the red and blue populations are dynamically distinct, with the red clusters sharing the host galaxy’s dynamical evolution and the blue clusters showing more erratic kinematic behaviour \citep{schuberth2010globular}.
Characterizing GC populations thus requires not only measuring their ages, metallicities, and spatial distributions, but also linking these properties to their formation pathways within broader frameworks of galaxy evolution. 

In this context, Spectral Energy Distribution (SED) fitting has become a particularly powerful tool, enabling the derivation of stellar population parameters from multi-band photometry. By modeling the integrated light of stellar systems, SED fitting allows age and metallicity estimates even where spectroscopic data are unavailable or limited.
In this work, we analyze 1017 new GC candidates scattered across seven nearby late-type galaxies within 5 Mpc. This work follows previous companion studies of \cite{schweder2025contribution} and \citeauthor{pedrolinprep} (in prep.), analyzing the GC candidates selected using a Principal Component Analysis (PCA) \citep{pearson1901liii, jolliffe2016principal} based Multi-Dimensional Color Analysis. Here, we focus on deriving stellar population parameters via SED fitting, characterizing GC metallicity and age distributions, and comparing these with both spectroscopic measurements and GCS models such as E-MOSAICS \citep{kruijssen2019mosaics}.
We characterize the physical properties and spatial distribution of these GCs, assess their implications for GCS assembly in LTGs, and highlight the importance of forthcoming multi-band surveys, which will open the possibility of extending our analysis to a much larger sample of galaxies in the near future.

This paper is organized as follows: in Section \ref{sec:data} we summarize the data used in this study, including the main source J-PLUS and auxiliary datasets from Euclid and JWST. Section \ref{sec:Method} is dedicated to explaining how we select our GC candidates and the specifications for applying SED fitting, justifying the code and the modules used. We present the results in Section \ref{sec:results}, showing age-metallicity relations for the GCSs in each of the galaxies in our sample, and comparing them to a set of simulations from E-MOSAICS. The paper is concluded with a discussion about the results and its caveats in Section \ref{sec:discussion} and the conclusions in Section \ref{sec:conclusion}.

\section{Data} 
\label{sec:data}
\begin{figure}
    \centering
    \includegraphics[width=\linewidth]{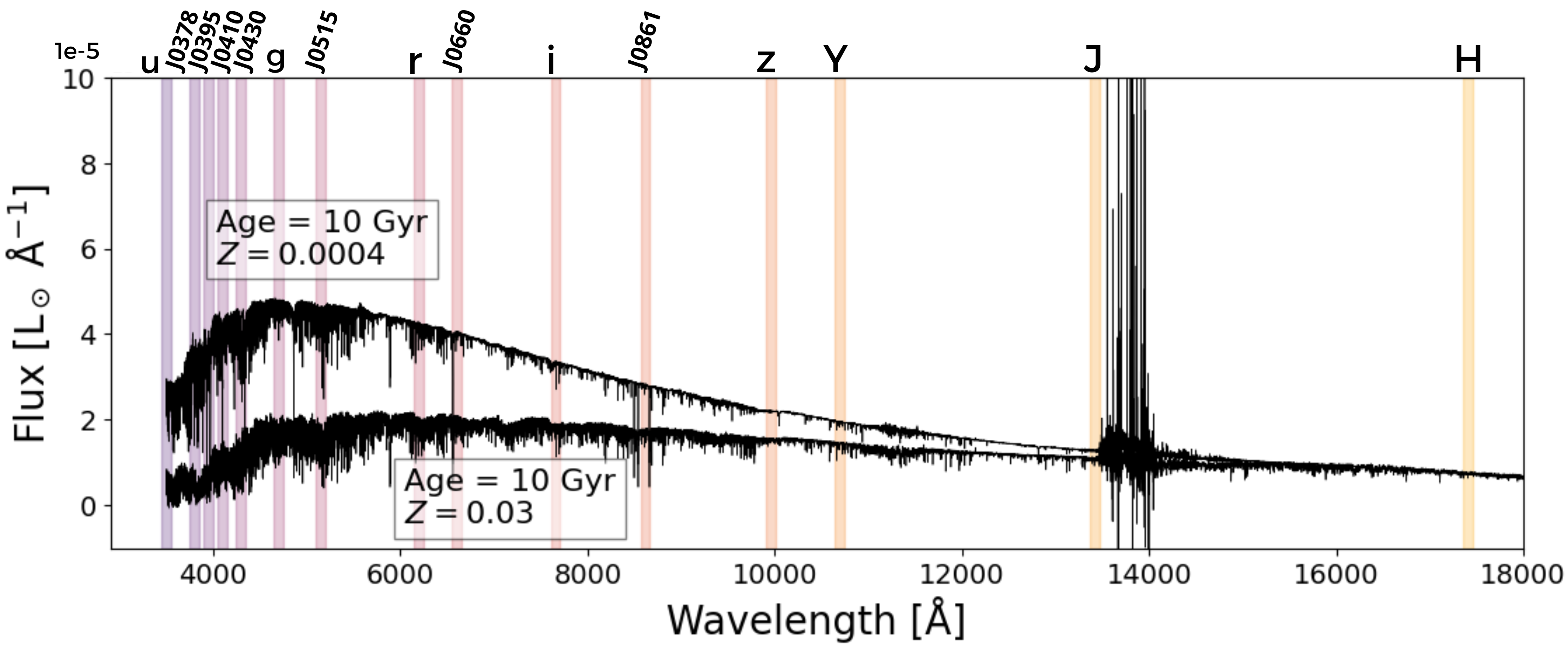}
    
    \caption{Example of two stellar population models from the XSL library: one at the lowest available metallicity (Z = 0.0004) and the other at the highest (Z = 0.03). Both correspond to an age of 10 Gyr, typical of old globular clusters. The background indicates the central wavelengths of the 12 J-PLUS and 3 Euclid bands.}
    \label{fig:ssp_models}
\end{figure}

We use data from the Data Release 2 (DR2, \citealt{2021A&A...654A..61L}) of the Javalambre Photometric Local Universe Survey \citep[J-PLUS,][]{cenarro2019j}, which is based on images collected from November 2015 to February 2020 by the 83-cm JAST80 telescope and T80Cam \citep{t80cam} at the Observatorio Astrofísico de Javalambre (OAJ, \citealt{oaj}). J-PLUS provides 12 optical filters, including 5 broad-band filters (\textit{ugriz}) similar to the Sloan Digital Sky Survey \citep[SDSS,][]{york2000sloan} and 7 narrow band filters (\textit{J0378, J0395, J0410, J0430, J0515, J0660, J0861}), covering the wavelength range of 3500–10,000 Å. The central wavelengths of the J-PLUS filters are shown in \figurename~\ref{fig:ssp_models}. Several of the narrow bands are specifically placed on key stellar absorption features, including the Ca II triplet sampled by \textit{J0861}, which is particularly sensitive to metallicity.
Following \citeauthor{pedrolinprep} (in prep.), who shows that the broad $uJAVA$ band has a median photometric uncertainty nearly an order of magnitude larger than that of the other bands, we exclude this band from the SED fitting analysis in this work. Furthermore, the SSP models used in this work provide limited coverage at the bluest wavelengths, as illustrated in \figurename~\ref{fig:ssp_models}, further supporting this decision.

In cases where data are available, we complement the J-PLUS photometry with space-based observations from the James Webb Space Telescope (JWST, \citealt{adamo2024bound}) and Euclid \citep{laureijs2011euclid}, which offer high-resolution imaging capabilities in the near-infrared (NIR) and optical wavelengths. 
For Euclid, counterparts are identified through catalog cross-matching using astrometric positions (RA, Dec), adopting a matching radius of 1'', consistent with the J-PLUS point-spread function (FWHM $<$ 1.5''). 
Given the significantly higher spatial resolution of Euclid/NISP (FWHM $\approx$ 0.4''), multiple Euclid sources could in principle fall within a single J-PLUS resolution element. However, visual inspection of the matched sources shows no evidence of multiple counterparts within the adopted radius, indicating that source blending does not significantly affect our sample.
JWST's advanced instrumentation allows for detailed morphological studies and visual inspections of GC candidates. As part of the Feedback in Emerging extrAgalactic Star clusTers (FEAST, \citealt{correnti2025feast}) program, NIRCam observations of the NGC 4449 system provide high-resolution NIR imaging, which we use for visual inspection of individual sources. No JWST-based photometry is included in our analysis.
The JWST data presented in this article were obtained from the Mikulski Archive for Space Telescopes (MAST) at the Space Telescope Science Institute. The specific observations analyzed can be accessed via \dataset[DOI: 10.17909/f0c1-2q25]{https://doi.org/10.17909/f0c1-2q25}.
Similarly, Euclid Early Release Observations \citep[ERO,][]{hunt2024euclid, larsen2025euclid} allowed for a closer look at candidates in the NGC 2403 system through NIR imaging. In both cases, the high spatial resolution of JWST and Euclid is primarily used to visually validate GC candidates and to distinguish them from background galaxies and foreground stars.
In contrast, J-PLUS provides a much larger number of photometric bands, creating a quasi-spectroscopic view of the sources. This makes J-PLUS a good primary photometric survey for nearby galaxies, as in this work, enabling robust constraints on stellar population properties through SED fitting.

\section{Methodology}
\label{sec:Method}

\subsection{Object Selection}
The full methodology employed here is described in \cite{schweder2025contribution} and \citeauthor{pedrolinprep} (in prep.); we refer to these articles for further details. Here, we summarize only the key steps relevant to the present work.

For each galaxy, GC candidate catalogs were produced using \texttt{Source-Extractor} \citep{bertin1996sextractor} on J-PLUS photometry, followed by a custom selection pipeline.
GC candidates were separated from other contaminant sources such as stars, compact galaxies, and high-redshift galaxies, using a combination of photometric (e.g., expected magnitudes and colors), morphometric (e.g., concentration index, roundness, elongation), and astrometric (e.g., proper motion) properties (e.g., \citealt{buzzo2022new, de-brito-silva+22}). 

Therefore, to further refine the GC candidate selection, we use a PCA-based Multi-Dimensional Color Analysis \citep{schweder2025contribution}, similar to the previous work on the M81-Triplet from \cite{chies2022j}.
This tool reduces our catalog’s dimensionality to reveal clustering patterns, with confirmed GCs from the literature providing the locus of GC-like objects in PC space.
Table \ref{tab:galaxy_sample} shows the number of new GC candidates for each galaxy in our sample.
Also, in \citeauthor{pedrolinprep} (in prep.) we find a contamination analysis for the case of NGC 2403, where it is determined that the measured confidence degree of the selection lies between 70.3-75.8$\%$.

\subsection{SED Fitting} \label{sec:sed_fitting}
SED fitting is a crucial tool for extracting stellar population parameters from integrated light measurements.
Unlike spectroscopy, which provides detailed spectral features but often requires significant observational resources, SED fitting leverages broad- and narrow-band photometry to estimate physical properties efficiently.
SED fitting involves comparing observed photometric data with a database of modules generated from stellar population synthesis codes or empirical observations. Parameters such as age, metallicity, star formation history, and dust attenuation are varied to find the best-fit model that reproduces the observed fluxes across multiple bands. This approach works especially well with wide-field surveys like J-PLUS, which offer rich multi-band coverage over a large sky area.

We selected the Code Investigating GALaxy Evolution \citep[CIGALE,][]{boquien2019cigale} for the SED fitting in this work, as it provides a flexible framework for such analyses.
CIGALE is a widely used SED fitting tool that employs Bayesian inference \citep{noll2009analysis} to estimate stellar population parameters. 
It is remarkably flexible, allowing 
for the implementation of a simple stellar population (SSP) module of our interest, the X-Shooter Library (XSL, see Section~\ref{sec:XSL}), which is not found in the default version of the code.
In CIGALE, metallicity ($Z$) is expressed as the mass fraction of metals to all elements. For consistency, we convert these values using the proxy for iron abundance, adopting
$[\mathrm{Fe/H}] \approx \log_{10}\left(\frac{Z}{Z_\odot}\right)$,
where $Z_\odot$ is the solar metallicity assumed to be 0.0152 \citep{caffau2011solar}. This allows the metallicity estimates from CIGALE to be directly compared with spectroscopic and photometric measurements of GCSs.
We note that this conversion assumes solar-scaled abundances and does not account for $\alpha$-enhancement, commonly observed in old GCs. In such cases, [Fe/H] would be lower by $\sim$0.1–0.2 dex for [$\alpha$/Fe] $\sim$ 0.25, typical of Milky Way GCs (\citealt{salaris1993alpha, dias2016fors2}), and this effect should be considered when comparing with spectroscopic values.
Finally, we adopt the metallicity classification of \cite{larsen2001properties}, which separates metal-poor and metal-rich GCs at [Fe/H] $= -1$. 

For this work, we take the traditional approach of considering unresolved GCs as nearly ideal SSPs. Therefore, we adopt the modules listed in Table \ref{tab:models}: Assuming a \cite{kroupa2001variation} initial mass function (IMF), we implement the \textit{sfhdelayed} star formation history (SFH) module, tailored for a single, rapid burst of star formation with no subsequent stellar formation activity—consistent with the SSP assumption. For that, we suppress the mass fraction of any late burst component.
We also vary the e-folding timescale parameter, where small values correspond to burst-like star formation—as expected for GCs—while larger values permit more extended episodes, though we still keep it limited to timescales below 100 Myr.
For dust attenuation, we use the \textit{dustatt\_modified\_starburst} module, which is based on the \cite{calzetti2000dust} attenuation law, and for dust emission, we adopt \textit{dale2014} \citep{dale2014}.

\begin{deluxetable*}{lcccccc}[ht]
\tablecaption{Properties of the galaxies analyzed in this study.\label{tab:galaxy_sample}}
\tablehead{
\colhead{\shortstack{Galaxy \\ (1)}} & \colhead{\shortstack{Morphological Class \\ (2)}} & \colhead{\shortstack{RA [deg] \\ (3)}} & \colhead{\shortstack{Dec [deg] \\ (4)}} & \colhead{\shortstack{d [Mpc] \\ (5)}} & \colhead{\shortstack{log$M_{halo}$[$M_\odot$] \\ (6)}} & \colhead{\shortstack{N$_{GC\ Candidates}$ \\ (7)}}
}
\startdata
M81 & SA(s)ab & 148.890 & 69.0667 & 3.70 & 12.56 & 349 (triplet) \\
M82 & Irr & 148.975 & 69.6825 & 3.61 & 12.10 & --- \\
NGC 3077 & I0 & 150.838 & 68.7339 & 3.85 & 11.36 & --- \\
NGC 2403 & SAB(s)cd & 114.214 & 65.5994 & 3.19 & 11.53 & 584 \\
NGC 4236 & SB(s)dm & 184.180 & 69.4656 & 4.41 & 11.39 & 71 \\
NGC 4244 & SA(s)cd & 184.375 & 37.8075 & 4.31 & 11.34 & 63 \\
NGC 4449 & IBm & 187.047 & 44.0944 & 4.27 & 11.42 & 74 \\
\enddata
\tablecomments{Column (2) is sourced from the NASA/IPAC Extragalactic Database (NED). Columns for coordinates (3) and (4), distance (5), and halo mass (6) are compiled from \citet{mutlu2021resolved}. Column (7) informs the number of GC candidates studied in this work.}
\end{deluxetable*}

\begin{deluxetable}{lccc}
\tablecaption{CIGALE modules and parameters.\label{tab:models}}
\tablehead{
\colhead{\shortstack{Parameter \\ (1)}} & \colhead{\shortstack{Value \\ (2)}} & \colhead{\shortstack{Description \\ (3)}}
}
\startdata
\hline
\multicolumn{2}{l}{\textbf{SFH: \textit{sfhdelayed}}} \\
\hline
tau$\_$main & 0.1, 1, 2, 3, 5, 50, 100 & e-folding time (Myr) \\
age$\_$main & 500 to 13250, steps of 250 & SFH range (Myr) \\
f$\_$burst & 0.0 & Mass fraction of late burst population \\
\hline
\multicolumn{2}{l}{\textbf{SSP: \textit{XSL}}} \\
\hline
Z & 0.0004, 0.004, 0.008, 0.02, and 0.03 & Metallicity (Z) \\
\hline
\multicolumn{2}{l}{\textbf{Dust Attenuation: \textit{dustatt$\_$modified$\_$starburst}}} \\
\hline
E(B$-$V)l & 0.01 to 0.7, steps of 0.1 & Color excess of the nebular lines (mag) \\
E(B$-$V)f & 0.25, 0.5, 0.75 & Reduction factor to calculate stellar continuum attenuation \\
powerlaw$\_$slope & $-1.0$ to 0.0, steps of 0.1 & Slope modifying the attenuation curve \\
\hline
\multicolumn{2}{l}{\textbf{Dust Emission: \textit{dale2014}}} \\
\hline
fracAGN & 0.0 & AGN fraction
\enddata
\tablecomments{Column (1) are the modules and column (2) the parameters used in CIGALE to fit the SEDs of the GC candidates, assuming a \cite{kroupa2001variation} initial mass function.}
\end{deluxetable}

\subsection{SSP Module Integration}\label{sec:XSL}

We implement the XSL stellar population modules \citep{verro+22} within CIGALE. These SSP models cover the wavelength range 3,000–25,000 \AA\ at a resolution of $R\approx10,000$ and are constructed using the Padova evolutionary tracks \citep{girardi2000evolutionary}.

Our choice for SSP models replaces the BC03 models the code adopts by default. The optical component in BC03 is built on the STELIB library \citep{stelib}, which is strongly weighted towards solar-metallicity stars, and the resulting bias in inferred metallicities has been documented in literature \citep{koleva+08,delgado+10}. Since metallicity is a primary quantity in this work, we judged this a substantive concern.

Secondly, the near-infrared light of old stellar populations is dominated by the red and asymptotic giant branches, and XSL treats this regime in detail, including empirical spectra of cool, metal-poor and carbon stars, with C-rich and O-rich giants modelled separately \citep{gonneau2020x}. This matters directly for our Euclid \textit{YJH} photometry, where these stars contribute most of the flux.

XSL provides a set of empirical spectra for stars of different spectral types, luminosity classes, and metallicities, observed in the UVB, VIS, and NIR \citep{chen2014x, gonneau2020x, verro+22a}.
The simple stellar population grid spans the metallicities $Z$ = 0.0004, 0.004, 0.008, 0.02, and 0.03 
and ages above 50 Myr. 
The metallicity floor at $Z=0.0004$, corresponding to [Fe/H] $\approx-1.6$, is a limitation of the module; for reference, only 25$\%$ of the Galactic GCs present metallicities below this threshold \citep{harris2010new}. 
In Section \ref{sec:discussion}, we discuss how this constraint leads to a compression of the low-metallicity tail, particularly when estimating the most metal-poor GCs.

Results obtained with alternative SSP models, and the tests supporting the choice described above, are reported in Appendix \ref{appendixC}.

Therefore, the combination of broad wavelength coverage from the optical to the NIR and metallicities ranging from $1/100$ solar to super-solar makes XSL a useful and robust reference for studies of intermediate- and old-age stellar populations.
Additionally, the inclusion of empirical spectra for cool, metal-poor, and carbon stars \citep{gonneau2020x} further enhances its usefulness for modeling the light of evolved populations.
\figurename~\ref{fig:ssp_models} shows two spectra from the XSL modules with the same age (10 Gyrs) but different metallicities ($Z = 0.004$ and $Z = 0.03$), and also shows, in the background, the central wavelengths of the bands from the J-PLUS and Euclid filter systems.

\section{Results}
\label{sec:results}

\subsection{M81-Triplet}
\begin{figure}
  \centering
  {\includegraphics[width=0.5\textwidth]{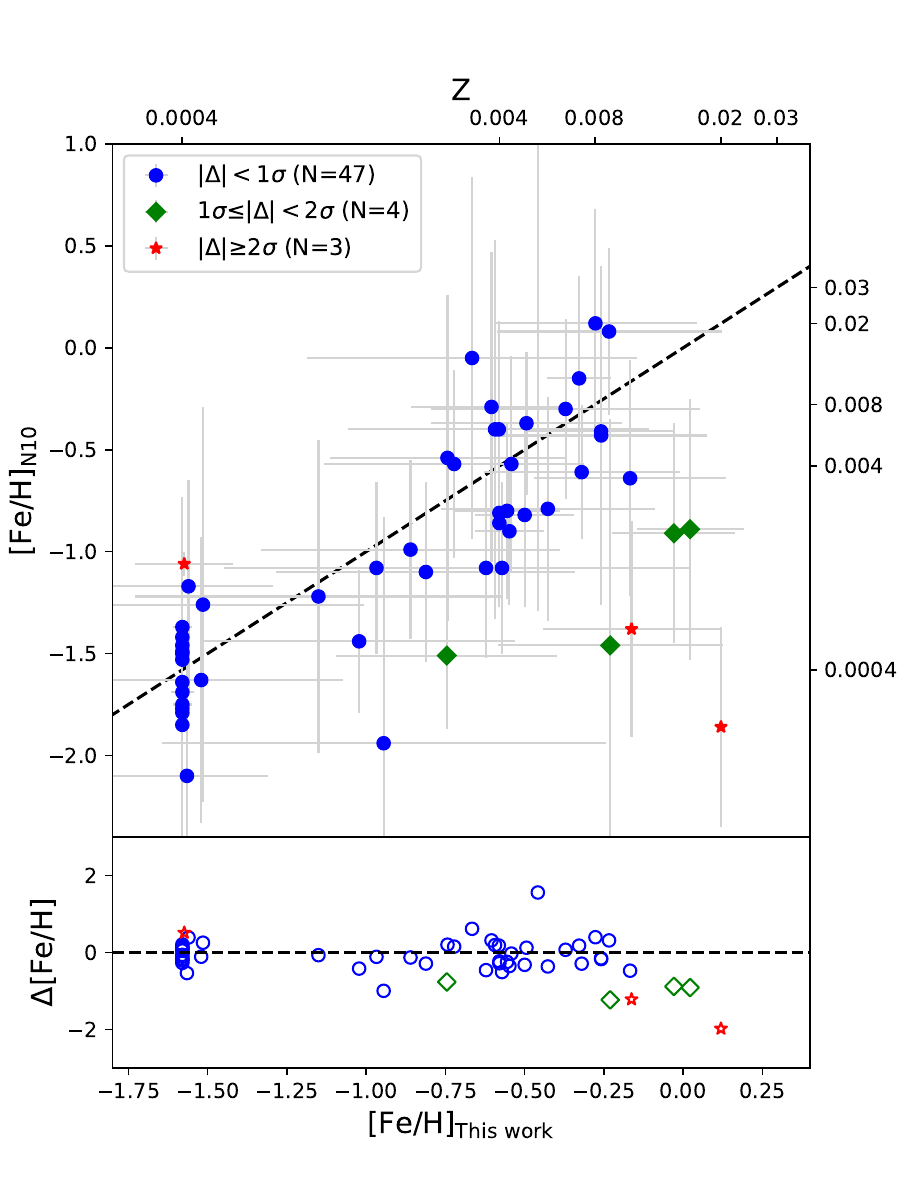}}
  \caption{Metallicity comparison for 54 confirmed GCs in the M81 system. In the $X$-axis, we plot our metallicities estimation, and in the $Y$-axis, the metallicities estimated in \cite{nantais2010}.
  Blue points represent clusters with metallicities consistent within $1\sigma$; green points indicate differences between $1\sigma$ and $2\sigma$; and red points correspond to discrepancies greater than $2\sigma$.}\label{fig:m81_catalog}
\end{figure}

\begin{figure}
    \centering
    \includegraphics[width=\linewidth]{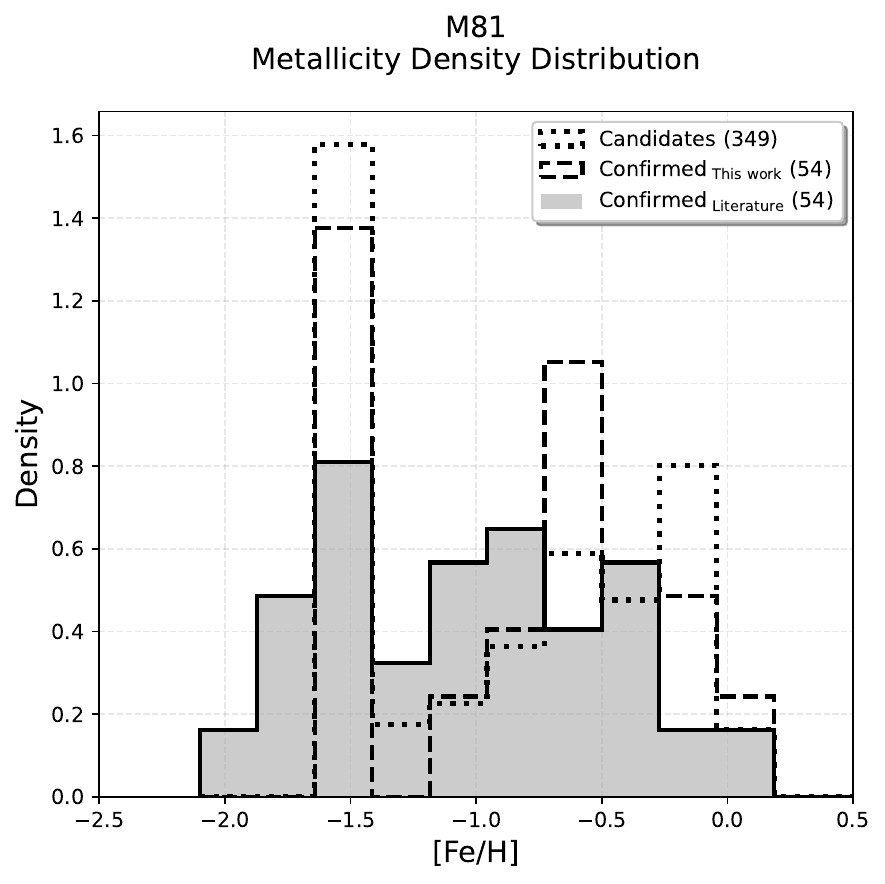}
    
    \caption{Metallicity density distributions for the 349 GC candidates across the whole M81-Triplet and the 54 confirmed GCs within the M81 galaxy. Filled columns represent metallicities found in the literature, and contours represent the metallicities estimated in this work. Dotted contour corresponds to the full candidate sample, and the dashed contour to the 54 confirmed GCs.}
    \label{fig:m81}
\end{figure}
The M81-Triplet field contains 349 GC candidates identified in \citeauthor{pedrolinprep} (in prep.), along with 93 confirmed GCs compiled from the literature \citep{perelmuter1995kinematics, schroder2002spectroscopy, saito2005subaru, nantais2010, lee2016spectroscopic, lomeli2024ages}. Although the combined available catalogs include a larger number of confirmed clusters, some of them are rejected due to a lack of J-PLUS photometry or present large uncertainties.
Additionally, the number of GC candidates reported by \citeauthor{pedrolinprep} (in prep.) is significantly smaller than the 642 candidates identified by \cite{chies2022j}, reflecting a more conservative selection strategy.

From the spectroscopically confirmed GCs cataloged by \cite{nantais2010}, 54 satisfy our quality criteria and were therefore included in our analysis. We compare our metallicity estimates, adopting $[\mathrm{Fe/H}] \approx \log_{10}\left(\frac{Z}{Z_\odot}\right)$, with the spectroscopic [Fe/H] measurements reported for these clusters.
In \figurename~\ref{fig:m81_catalog} we show the consistency between our metallicity estimates and those reported in the literature.
To assess the level of agreement, we compared the two datasets and divided the results according to the combined (quadrature) uncertainties. We find that approximately $96\%$ of CIGALE results for the confirmed GCs lie within $2\sigma$ of the literature values, while only three GCs ($\sim4\%$) show discrepancies larger than $2\sigma$, demonstrating that the multi-band SED fitting approach produces metallicities consistent with spectroscopy. This agreement provides a strong validation for our methodology, reinforcing its suitability for studying the stellar populations of new GC candidates in the remaining galaxies of our sample. 

Through SED fitting, we estimated the ages and metallicities of the 349 GC candidates in the M81-Triplet.
\figurename~\ref{fig:m81} shows the resulting metallicity density distribution, which displays a bimodal disposition for both confirmed and GC candidates: a metal-poor peak at [Fe/H] $\approx-1.6$ and a metal-rich peak at [Fe/H] $\approx-0.6$ (for confirmed GCs), followed by a peak at [Fe/H] $\approx-0.1$ (for GC candidates).
This result is consistent with previous studies. \cite{nantais2010} analyzed 108 GCs in the M81 system and reported metallicity peaks at [Fe/H] $\approx-1.55$ and $-0.61$, while \citet{ma2013metal} found a similar bimodality for 144 GCs, with peaks at [Fe/H] $\approx-1.51$ and $-0.58$.
Moreover, \cite{chies2022j} used a training sample of confirmed GCs to derive the metallicity density function (MDF) of their candidates, finding a broad distribution ($-2.5 \lesssim$ [Fe/H] $\lesssim 0.5$) with a tail towards the metal-rich end ($-0.5 \lesssim$ [Fe/H] $\lesssim 0.7$).

\subsection{NGC 2403}
\begin{figure}
  \centering
  {\includegraphics[width=0.47\textwidth]{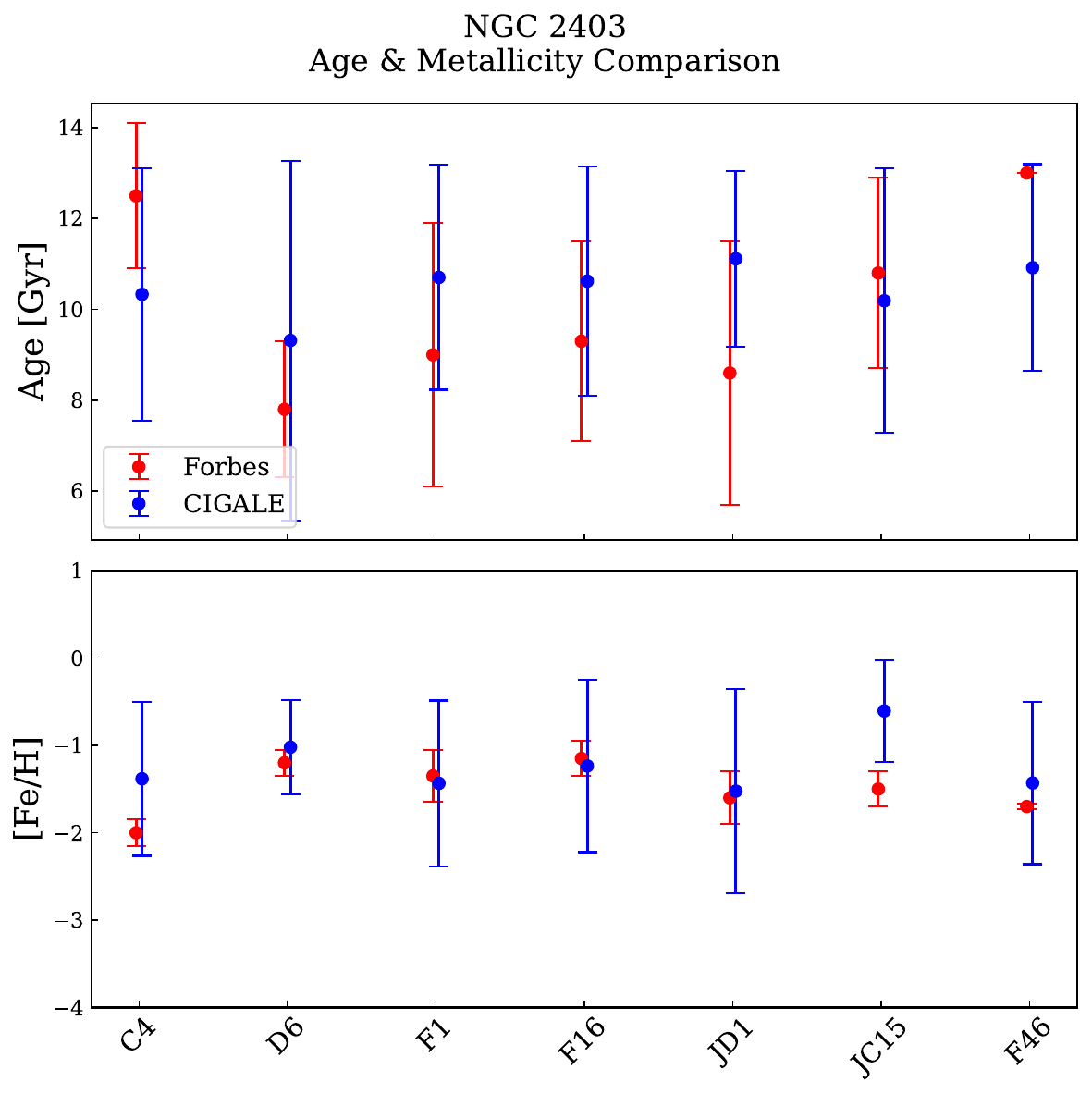}}
  \caption{Direct comparison of age and metallicity estimations from \cite{forbes2022low} confirmed objects (red), and the results from the SED fitting using CIGALE (blue).}\label{fig:ngc2403_age_metal_forbes}
\end{figure}
For NGC 2403, we use the KCWI spectroscopic measurements of seven globular clusters from \cite{forbes2022low} to compute another comparison between photometric and spectroscopic age and metallicity estimates. 
We show in \figurename~\ref{fig:ngc2403_age_metal_forbes} 
that the ages and metallicities derived with our methodology are consistent, within uncertainties, with those obtained from full spectral fitting using pPXF \citep{cappellari2012ppxf}. We find a median relative difference of $\sim14\%$ in age and a median offset of $\sim$0.18 dex in [Fe/H]. The comparison between the observed spectra for each of the GCs and the best-fit model from our SED fitting can be found in Appendix~\ref{appendixA}.

\begin{figure}
  \centering
  {\includegraphics[width=0.47\textwidth]{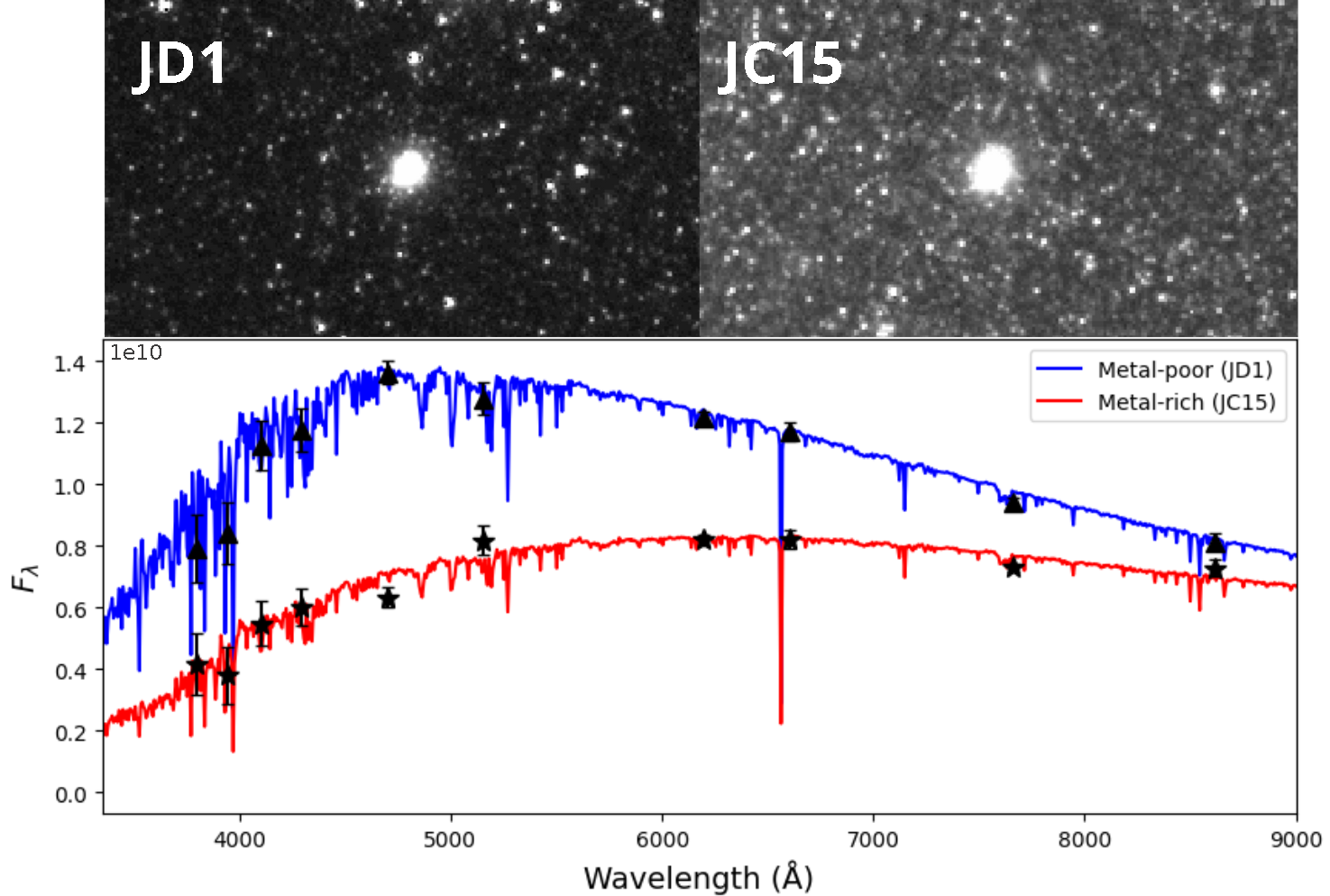}}
  \caption{Euclid imaging of two confirmed GCs from the literature, together with their best-fit CIGALE spectra. The blue spectrum and corresponding upper-left cutout (JD1) represent a metal-poor GC ([Fe/H] $\approx -1.52$), while the red spectrum and upper-right cutout (JC15) correspond to a metal-rich GC ([Fe/H] $\approx -0.60$). Black points indicate the observed photometric fluxes used in the SED fitting.}\label{fig:spectra_metal_poor_rich}
\end{figure}

Furthermore, high-resolution imaging from JWST and Euclid enables detailed visual inspections of selected GC candidates. 
For NGC 2403, we present in \figurename~\ref{fig:spectra_metal_poor_rich} two examples of confirmed GCs imaged by Euclid in \cite{larsen2025euclid}, where we also illustrate their best-fit spectra according to CIGALE: one estimated to be metal-poor ([Fe/H] $\approx -1.52$) and the other, metal-rich ([Fe/H] $\approx -0.60$), following the classification criterion of \cite{larsen2001properties}, which separates the two populations at [Fe/H] $= -1$.
We identify that 13$\%$ of the 584 candidates are more metal-poor, while the other 87$\%$ are more metal-rich.

\begin{figure}
  \centering
  {\includegraphics[width=0.49\textwidth]{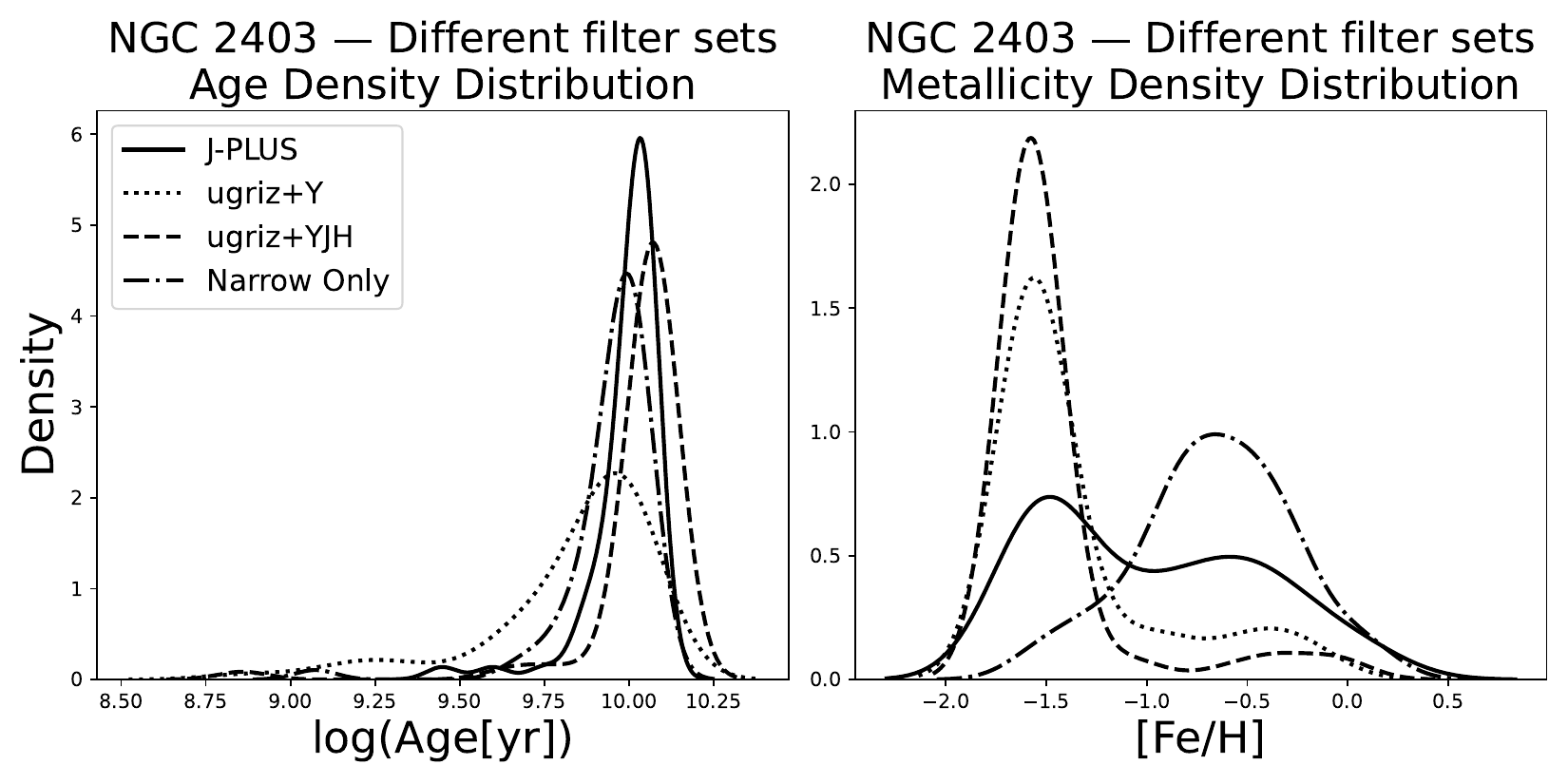}}
  \caption{Age and metallicity distributions of GC candidates in the NGC 2403 system, comparing the results from using different sets of filters, including the 12 bands from J-PLUS (solid line), a LSST-like filter configuration (dotted line), composed of the \textit{ugriz} bands from J-PLUS, and the \textit{Y} band from Euclid, we also show the results for adding the intermediate bands \textit{H} and \textit{J} to this LSST-like set (dashed line), and finally the results from using only the 7 narrow bands from J-PLUS (dash-dotted line).}\label{fig:ngc2403_lsst_vs_jplus}
\end{figure}

Using the photometric data released in the ERO, we combine the \textit{YHJ} bands from Euclid with the \textit{ugriz} bands from J-PLUS to approximate a filter set similar to that of LSST \citep{ivezic2019lsst}.
\figurename~\ref{fig:ngc2403_lsst_vs_jplus} presents the resulting age and metallicity estimates for a sample of candidates observed photometrically in both surveys, comparing different filter combinations. 
We find that all filter sets return similar age estimates, with a variance in concentration mainly for \textit{ugriz}$+$\textit{YJH}. 
However, we find that filter sets composed exclusively of broad bands recover only the low-metallicity wing of the distribution, whereas those that use only narrow bands recover the high-metallicity end primarily. 
This result can be explained by the fact that the J-PLUS narrow-band filters used probe spectral features associated with ionized gas, star-forming regions, and stellar populations, which are generally linked to younger and more chemically enriched environments.
In contrast, J-PLUS full filter set, which includes both narrow and broad bands, is able to capture the full metallicity range, discerning both metal-poor and metal-rich candidates.
This highlights the importance of including filters centered on spectral regions that are particularly sensitive to metallicity, such as those of J-PAS \citep{bonoli2021minijpas}. 

We note that results derived using filter sets that include the Euclid \textit{YJH} infrared bands should be interpreted with caution, as these wavelengths fall in a region where the XSL models are affected by atmospheric interference.

\subsection{NGC 4236, NGC 4244, and NGC 4449}
NGC 4236, NGC 4244, and NGC 4449 are also found to be largely dominated by old candidates. However, each of these systems shows a noticeably higher fraction of intermediate-age clusters relative to the more massive galaxies NGC 2403 and M81. The metallicity distributions in these galaxies exhibit bimodality, with peaks at [Fe/H] $\approx -1.25$ and $\approx -0.40$, indicating that their GCSs are moderately enriched compared to the most massive galaxy in our sample, M81.

NGC 4244 hosts the most metal-rich GC population in our sample, with a median metallicity of [Fe/H] $\approx-0.47$, followed by NGC 4236 ([Fe/H] $\approx-0.55$) and NGC 4449 ([Fe/H] $\approx-0.58$). Consistent with this trend, NGC 4244 also exhibits a relatively small fraction of metal-poor clusters, with only 20$\%$ of its GC candidates having [Fe/H] $< -1$. Among the galaxies analyzed, only NGC 2403 shows a lower metal-poor fraction, at 12$\%$.

In addition to the photometric analysis, we also performed a visual inspection of selected candidates around NGC 4449 within the JWST coverage.
In Appendix~\ref{appendixB} we display two of these visually inspected candidates, both showing spherical shapes and smooth light profiles, along with their best-fit models colored by metallicity (red for less metallic, blue for more metallic).

\subsection{E-MOSAICS}
\cite{kruijssen2019mosaics} presents a set of 25 cosmological zoom-in simulations of Milky Way-mass galaxies, specifically targeting halo masses in the range of 
log(M$_{200}$/M$_\odot$) $\approx$ 11.85 -- 12.38. The suite spans diverse assembly histories, ensuring that the simulated galaxies cover a wide range of star formation rates, merger events, and chemical evolution pathways. They show that the age-metallicity distribution (AMD) of GCs can be used to trace galaxy formation and to disentangle \textit{in-situ} formation from accreted events.
By quantifying 13 metrics from the GC AMD and correlating them with 30 galaxy formation and assembly properties, the authors show that GC metallicities and ages can be used to reconstruct the  halo mass growth and chemical enrichment histories, identify minor merger events (though not major ones), and recover the galaxy’s merger tree by detecting progenitors with stellar masses 
$M_\star \gtrsim 10^{8}M_\odot$ in the redshift range $1\le z\le2.5$.

\begin{figure}
  \centering
  {\includegraphics[width=0.47\textwidth]{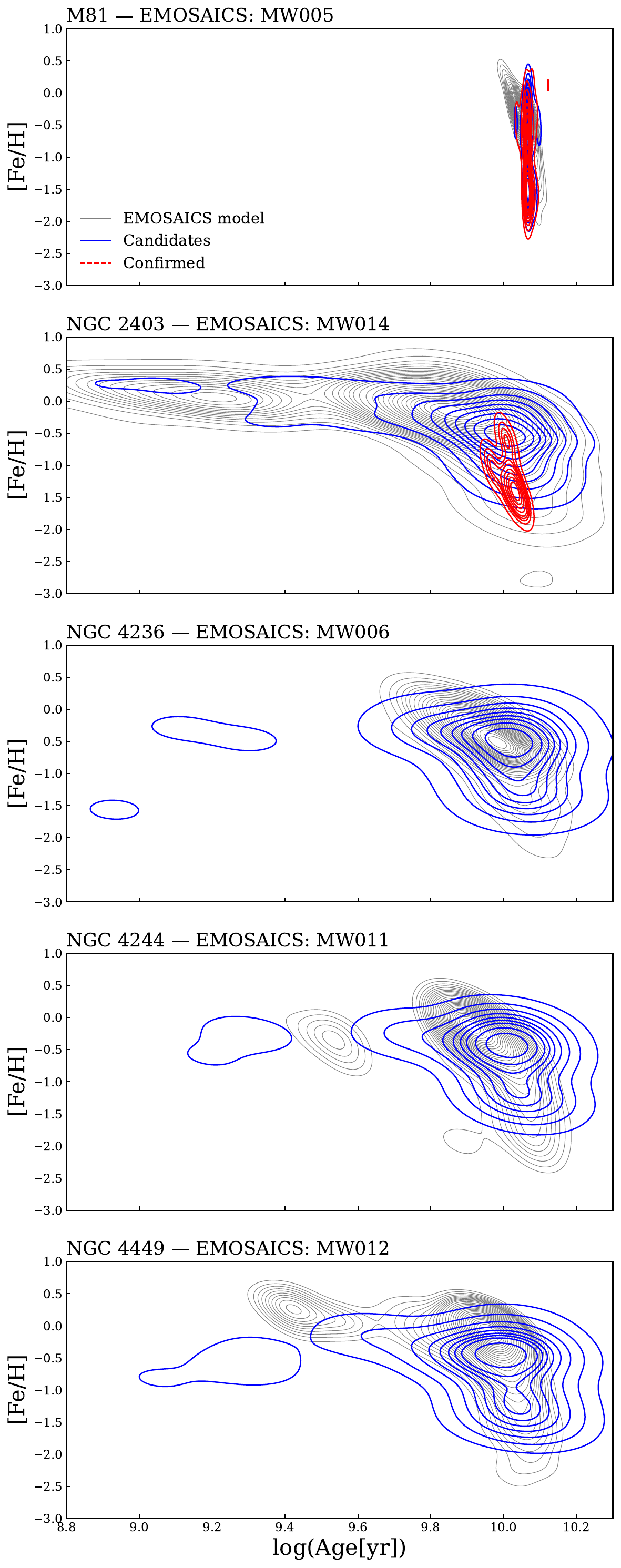}}
  \caption{Comparison between the age–metallicity distributions of GC candidates in our sample and their best-matched E-MOSAICS simulations. Gray contours represent the stellar cluster populations from the E-MOSAICS models, blue contours show the distributions of all GC candidates in each galaxy, and red dashed contours indicate the confirmed GCs when available.}\label{fig:gcs_emosaics_mosaic}
\end{figure}

When comparing the GC age–metallicity contours of the seven galaxies in our sample to the E-MOSAICS simulations (see \figurename~\ref{fig:gcs_emosaics_mosaic}), we visually inspected the AMD morphology of each galaxy and identified the simulations that most closely reproduce the overall contour shapes, including the location of the concentrations, and the extensions in age–metallicity values. We observe a range of arrangements that are well reproduced by different runs in the suite. Specifically, MW005 matches the compact distribution of well-developed GCs spanning metal-poor to metal-rich values seen in M81; MW014 reproduces the more extended distribution containing intermediate-age candidates in NGC 2403; MW006 captures the concentration of old candidates observed in NGC 4236; and MW011 and MW012 reproduce the two more predominant concentrations of old and intermediate-age GCs candidates in NGC 4244 and NGC 4449, respectively.

It is important to note that there is a discrepancy between the masses of the best-matching simulated halos and those reported in the literature for the galaxies in our sample (see Table \ref{tab:galaxy_sample}).
This mismatch is not unexpected, as the halo masses of our galaxies fall outside the mass range covered by the E-MOSAICS simulations, being systematically lower for NGC 2403, NGC 4236, NGC 4244, and NGC 4449, and significantly higher for M81.
Nevertheless, we are still able to find good matches despite this mass difference. This indicates that the GC AMD primarily reflects the early assembly and enrichment history of a galaxy, rather than its final halo mass. 
In other words, different halos can converge toward similar GC AMDs if they share comparable star formation, gas-accretion patterns, and merger events. 
Therefore, we treat the matches as evidence that the galaxies’ GCSs follow assembly patterns similar to those simulated, rather than as exact halo analogues.

\begin{figure}
  \centering
  {\includegraphics[width=0.49\textwidth]{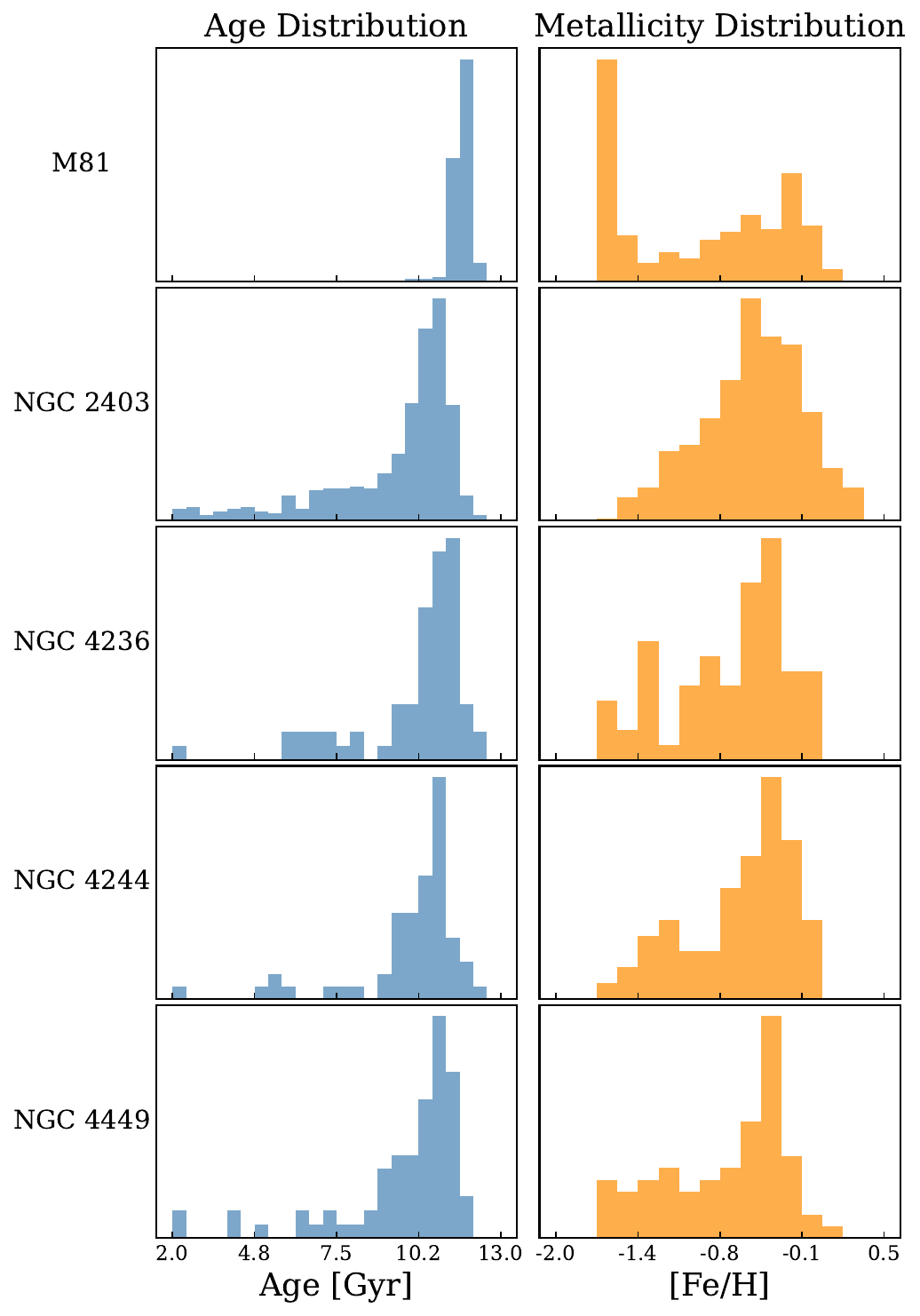}}
  \caption{Age and metallicity distributions of the GC candidates in each galaxy system, based on the best-fitting CIGALE models.}\label{fig:age_metal_mosaic}
\end{figure}

\begin{figure*}[p]
    \centering

    \begin{subfigure}{\textwidth}
    \centering
        \includegraphics[width=0.5\linewidth, angle=90]{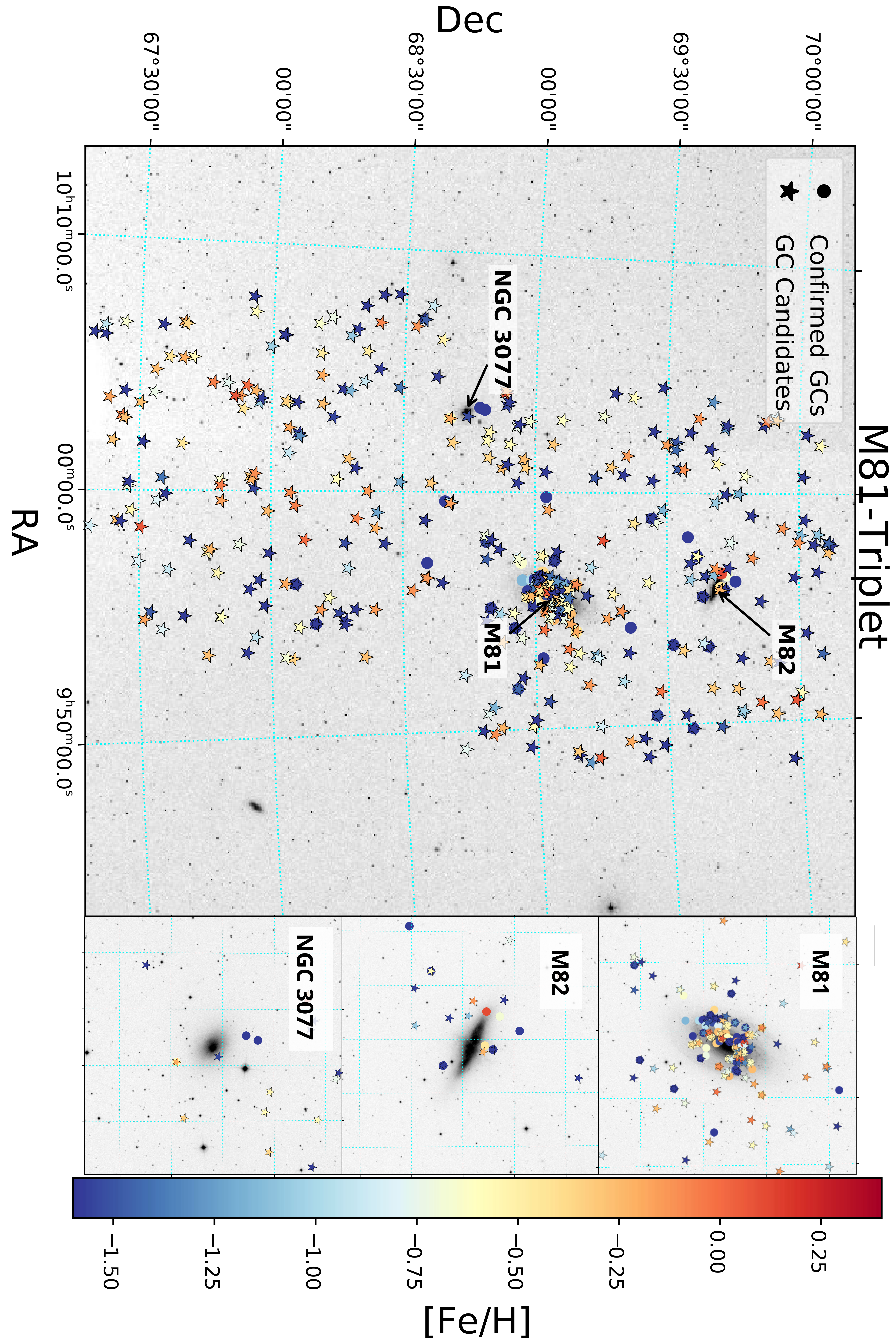}
    \end{subfigure}
    \hfill
    \begin{subfigure}{\textwidth}
    \centering
        \includegraphics[width=0.4\linewidth, angle=90]{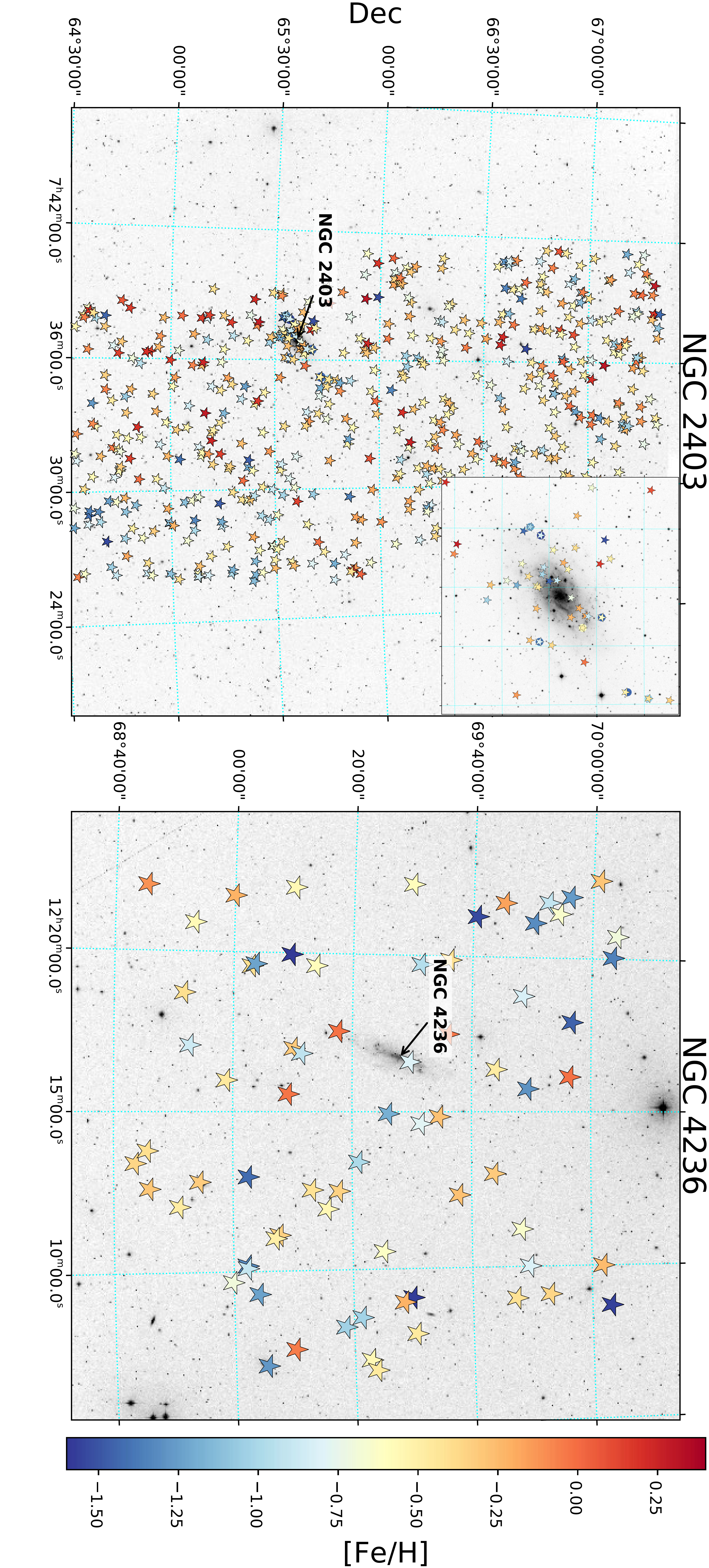}
    \end{subfigure}

    \begin{subfigure}{\textwidth}
    \centering
        \includegraphics[width=0.3958\linewidth, angle=90]{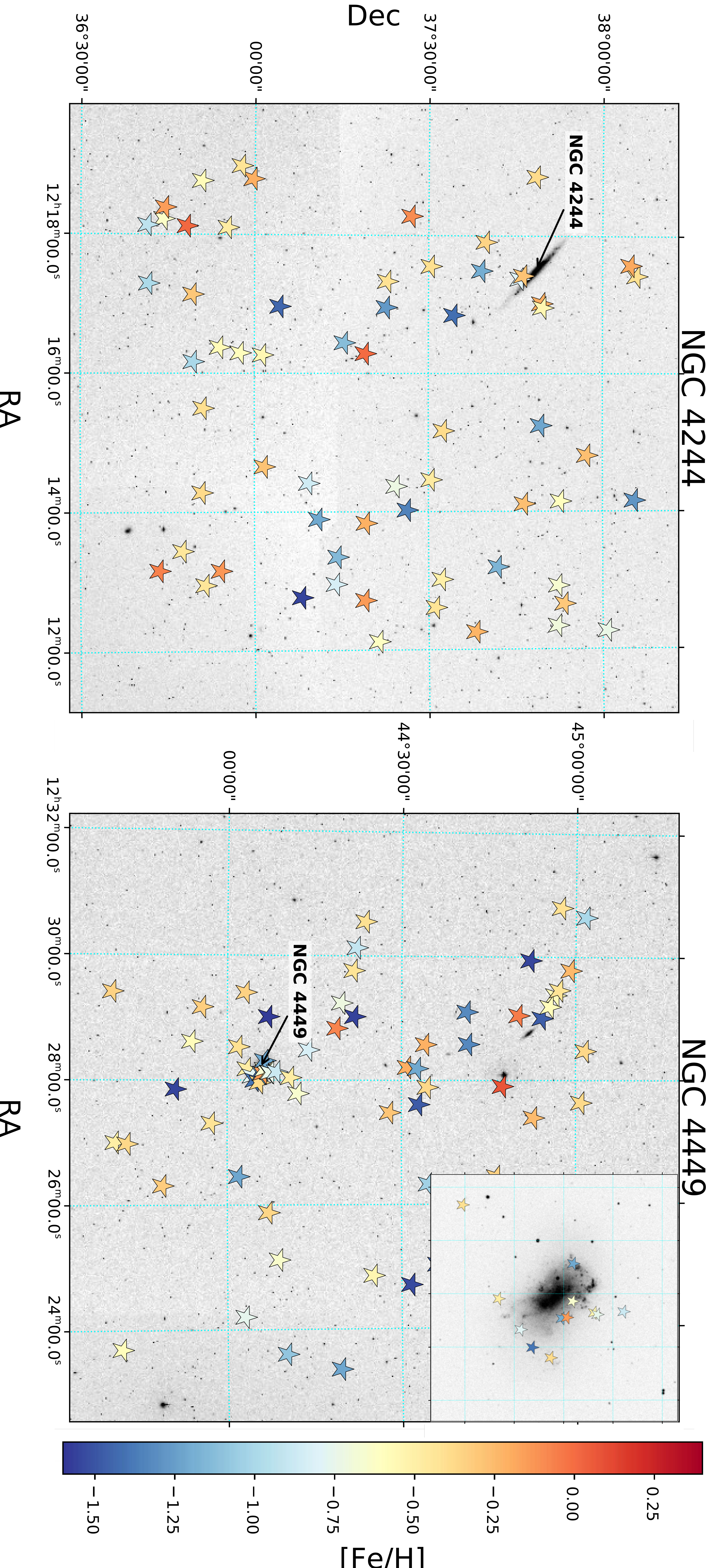}
    \end{subfigure}

    \caption{
        Mosaic of the seven galaxy fields in our sample, displaying the GC candidates color-coded by their metallicity. For M81 and NGC 2403, confirmed GCs from the literature are also shown. The background images are from the Digitized Sky Survey (DSS) retrieved through the SkyView Virtual Observatory service.
    }
    \label{fig:mosaic_fields_DSS}
\end{figure*}

\section{Discussion} 
\label{sec:discussion}

In this work, we adopt the XSL SSP models based on Padova isochrones \citep{girardi2000evolutionary}, which present a floor metallicity of $Z=0.0004$. As a result, our derived metallicity distributions show a noticeable accumulation of objects at $Z=0.0004$ (corresponding to [Fe/H] $\approx -1.6$), reflecting the lower limit of the model grid. Clusters with true metallicities below this threshold are effectively “piled up” at the minimum value. Therefore, the low-metallicity tail of our distributions should be interpreted as an upper limit, as it may be artificially truncated by the SSP coverage.
Furthermore, works such as \cite{garro2024over} show that crowding and foreground-star contamination highly affect the metal-rich regimes. Consequently, in future works (\citeauthor{thayseinprep} in prep.), we will also closely study the high-metallicity tail of the distributions, checking for old super-metallic objects originating from likely star contamination.
We compile the age and metallicity distributions for each galaxy system in \figurename~\ref{fig:age_metal_mosaic}, and in Appendix~\ref{appendixD} we show a part of the full catalog. 
We found that the M81-Triplet has a dominance of well-developed GCSs (log(age/yr) $\gtrsim$ 10), with a bimodal metallicity distribution that aligns with previous spectroscopic studies of M81’s GCs and might be interpreted as the result of the proposed scenario from
\cite{cote1998formation}, where the metal-rich GCs are formed through internal processes in the host galaxy (\textit{in-situ}), while the metal-poor GCs were formed in less massive satellite systems and later acquired by the host galaxy through merging events.
In both cases, metal-poor (blue) GCs are expected to dominate the outskirts of the system, while metal-rich (red) GCs are typically found closer to the galactic centers.
This spatial segregation is evident in \figurename~\ref{fig:mosaic_fields_DSS}, where the confirmed GCs with higher metallicities derived using CIGALE are located near the M81–M82–NGC 3077 system in association with the inner regions of the galaxies, while metal-poor clusters dominate the outer halo regions.
The corresponding age distributions are shown in Appendix~\ref{appendixE}.

NGC 2403 also shows a predominantly old GC population ($\approx$10–11 Gyr), with a decreasing tail of candidates toward intermediate ages, suggesting that most clusters formed early in the galaxy’s assembly. The metallicity distribution is spread and contains one identifiable peak at [Fe/H] $\sim -0.5$.

For NGC 4236, NGC 4244, and NGC 4449, the GC candidates remain predominantly old, but each system shows a more significant presence of intermediate-age objects compared to the more massive system, M81. 
The metallicity distributions in these galaxies peak strongly at [Fe/H] $\approx-0.40$, and a second, less pronounced peak at [Fe/H] $\approx-1.25$. This suggests that these GCSs are more moderately enriched compared to the most massive system in the sample, M81.

\section{Conclusion}
\label{sec:conclusion}
In this study, we have examined the properties of 1141 new GC candidates within, and around, seven nearby late-type galaxies—M81, M82, NGC 3077, NGC 2403, NGC 4449, NGC 4236, and NGC 4244—using a combination of multi-wavelength photometry, high-resolution imaging, and SED fitting.
A summary of the main results of this work includes:

\begin{itemize}
    \item Identification and validation of GC candidates across a range of galaxy morphologies, utilizing a combination of PCA-based selection, SED fitting with CIGALE, and visual inspection with Euclid and JWST images.
    \item Validation of the reliability of SED fitting through comparison with literature metallicities for confirmed GCs in M81 and NGC 2403, highlighting that fits based exclusively on narrow-band photometry tend to preferentially recover the metal-rich tail of the distribution, while those relying only on broad-band data are more sensitive to the metal-poor regime. A reliable reconstruction of the full [Fe/H] distribution therefore requires the combined use of both narrow- and broad-band filters.
    \item Derivation of stellar population parameters (ages and metallicities), reveals a bimodal metallicity distribution for M81, a spread distribution for NGC 2403, and a more metal-rich centered distribution for NGC 4236, NGC 4244, and NGC 4449.
    \item Visual comparisons between the observed and simulated GC age–metallicity distributions reveal that diverse assembly histories in E-MOSAICS can reproduce the main features of our galaxies, pointing to the connection between GC populations and galaxy formation histories.
    
\end{itemize}
The methodology developed by our group within the J-PLUS and Euclid frameworks is readily adaptable to the data-processing pipelines of forthcoming large surveys such as LSST and J-PAS. 
LSST will deliver ultra-deep observations, reaching a depth of $r\sim27$ by the end of its ten-year survey \citep{ivezic2019lsst}. This sensitivity will enable the detection and study of faint, diffuse objects, significantly improving our understanding of GCs across different environments.
On the other hand, the 57 narrow-band filters of J-PAS, spaced by approximately 100 {\AA} \citep{xiao2021mini}, will provide photometric precision that approaches spectroscopic quality. 
This will enable us to perform detailed studies of the stellar populations of GCs on different galaxy types, also giving us a clean sample of clusters in nearby galaxies. 

\section{acknowledgments}
We thank the referee for their thorough reading of the manuscript and for their thoughtful and constructive reports, which have helped us strengthen and improve the paper.
We thank Duncan A. Forbes and Jonah S. Gannon for kindly providing the spectra for the seven globular clusters in the NGC 2403 system studied in \cite{forbes2022low}.
PC acknowledges support from Conselho Nacional de Desenvolvimento Científico e Tecnológico (CNPq) under grant 308715/2025-0.
ACS acknowledges support from FAPERGS (grants 23/2551-0001832-2 and 24/2551-0001548-5), CNPq (grants 314301/2021-6, 312940/2025-4, 445231/2024-6, and 404233/2024-4), and CAPES (grant 88887.004427/2024-000, and Proj. 0001).

Based on observations made with the JAST80 telescope and T80Cam camera
for the J-PLUS project at the Observatorio Astrofísico de
Javalambre (OAJ), in Teruel, owned, managed, and operated by the Centro
de Estudios de Física del  Cosmos de Aragón (CEFCA). We
acknowledge the OAJ Data Processing and Archiving Unit (UPAD;
\citealt{upad}) for reducing the OAJ data used in this work.

Funding for the J-PLUS Project has been provided by the Governments of
Spain and Aragón through the Fondo de Inversiones de Teruel; the
Aragonese Government through the Research Groups E96, E103, E16\_17R,
E16\_20R, and E16\_23R;  grants PID2024-162229NB-I00,
PID2024-155572NB-C21, and PID2024-155572NB-C22
(MICIU/AEI/10.13039/501100011033 and ERDF/EU); the Spanish Ministry of
Science and Innovation (MCIN/AEI/10.13039/501100011033 y FEDER, Una
manera de hacer Europa) with grants PID2021-124918NB-C41,
PID2021-124918NB-C42, PID2021-124918NA-C43, and PID2021-124918NB-C44;
the Spanish Ministry of Science, Innovation and Universities
(MCIU/AEI/FEDER, UE) with grants PGC2018-097585-B-C21 and
PGC2018-097585-B-C22; the Spanish Ministry of Economy and
Competitiveness (MINECO) under AYA2015-66211-C2-1-P, AYA2015-66211-C2-2,
AYA2012-30789, and ICTS-2009-14; and European FEDER funding
(FCDD10-4E-867, FCDD13-4E-2685). The Brazilian agencies FINEP, FAPESP,
and the National Observatory of Brazil have also contributed to this
project.
Artificial intelligence tools were used to assist with the preparation and editing of the text. The author takes full responsibility for the scientific content, analyses, interpretations, and conclusions presented in this work.

\begin{contribution}
ACS and CB designed and directed the project; PF wrote and prepared the original manuscript draft; ACS, CB, PC, and MACG developed the SED fitting methodology; PSL, NSS, JPC, and RSS performed the data curation and software development related to the GC candidate selection; TP, PC, and NI contributed expertise on stellar populations; ACS, CB, PC, PSL, JPC, TP, NSS, NI, LAG-S, MACG, EGMP, HDS, CLS, and AJC reviewed and edited the manuscript; CLS, HVR, AJC, AMF, RA, AE, DCH, RD, CHM, MM, LS, and JV were responsible for data development.

\end{contribution}

\facilities{Euclid, GAIA, IRSA, J-PLUS, JWST.}

\software{CIGALE~\citep{boquien2019cigale},
astropy~\citep{robitaille2013astropy},
SciPy~\citep{virtanen2020scipy},
Matplotlib~\citep{Hunter2007},
PCA~\citep{pearson1901liii, jolliffe2016principal},
NumPy~\citep{harris2020array},
SExtractor~\citep{bertin1996sextractor},
Pandas~\citep{reback2020pandas},
}

\appendix

\section{NGC 2403: KCWI Spectra and XSL Model Comparison}
\label{appendixA}

\begin{figure*}[p]
    \centering
    \includegraphics[
        width=\textwidth,
        height=0.9\textheight,
        keepaspectratio
    ]{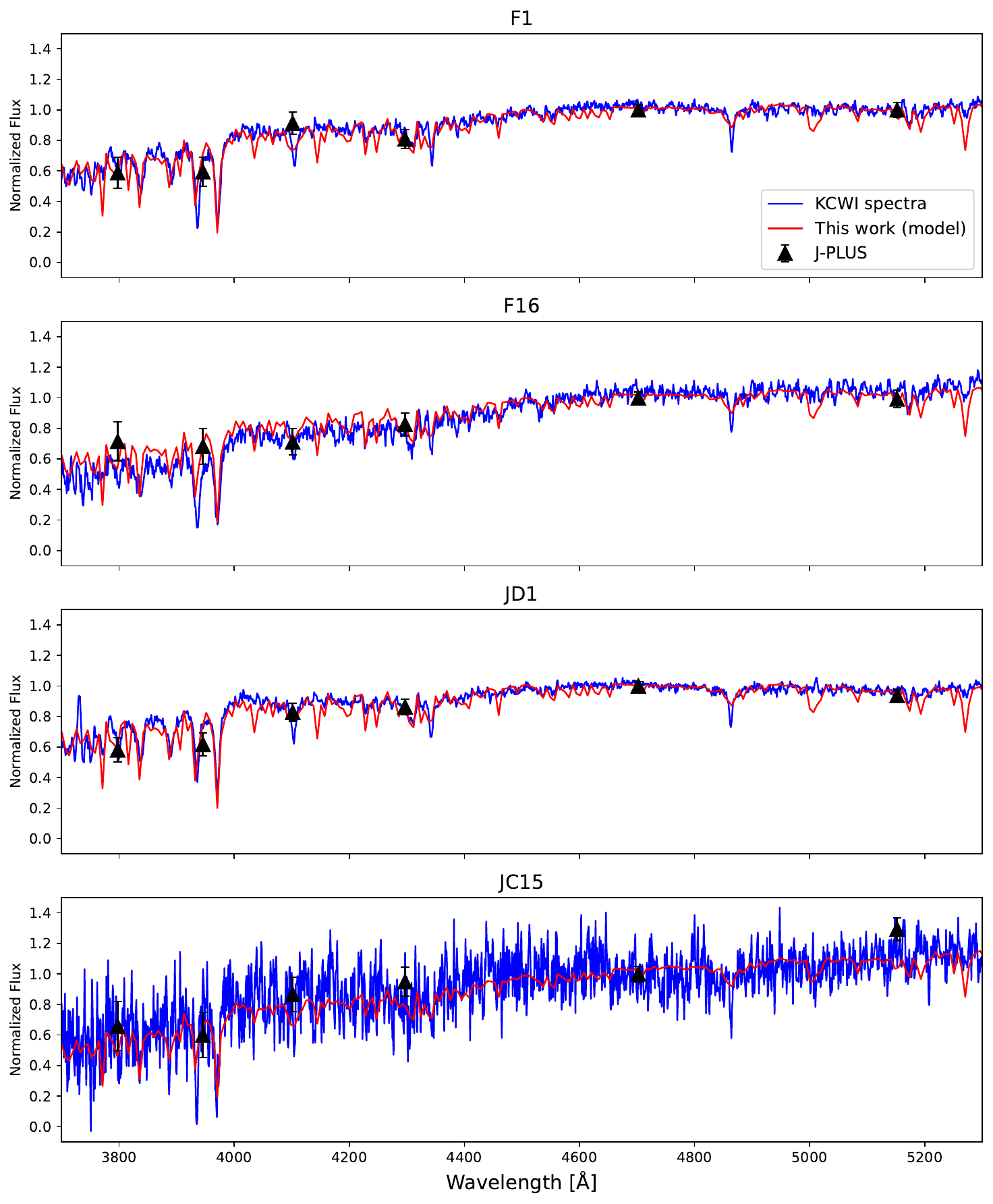}
    \caption{
        Best CIGALE fit for confirmed GCs in NGC 2403, compared to the spectra
        taken from the Keck II telescope using the KCWI imager slicer.
    }
    \label{fig:ngc2403_spectra}
\end{figure*}

\clearpage

\section{NGC 4449: imaged globular cluster candidates}
\label{appendixB}

\begin{figure}[H]
    \centering
    \includegraphics[width=\linewidth]{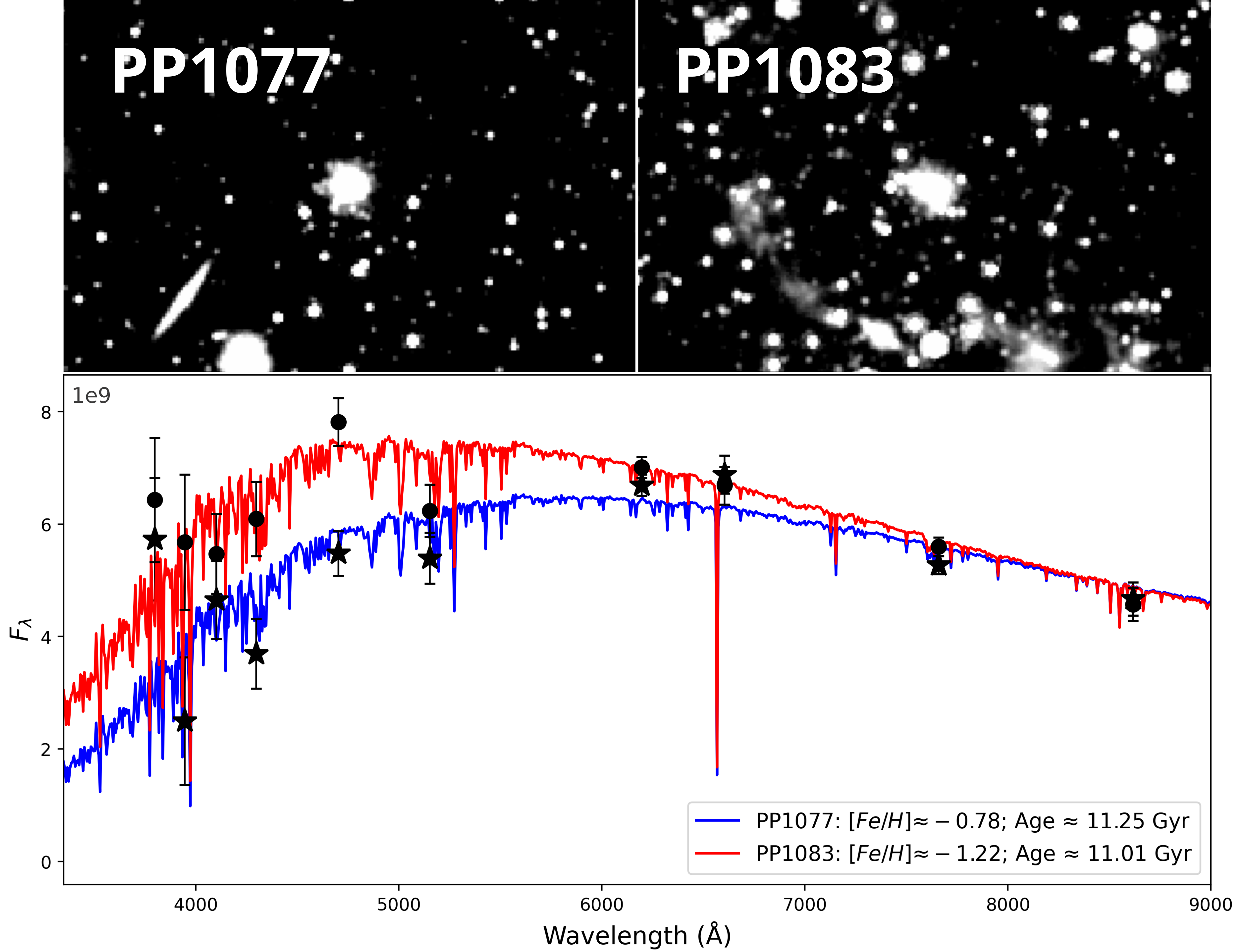}
    \caption{
        Best CIGALE fit for GC candidates visually inspected in NGC 4449 via
        JWST imaging.
    }
    \label{fig:ngc4449_spectra}
\end{figure}

\section{SSP models comparison}
\label{appendixC}

\begin{figure}[t]
    \centering
    \includegraphics[width=\linewidth, keepaspectratio]{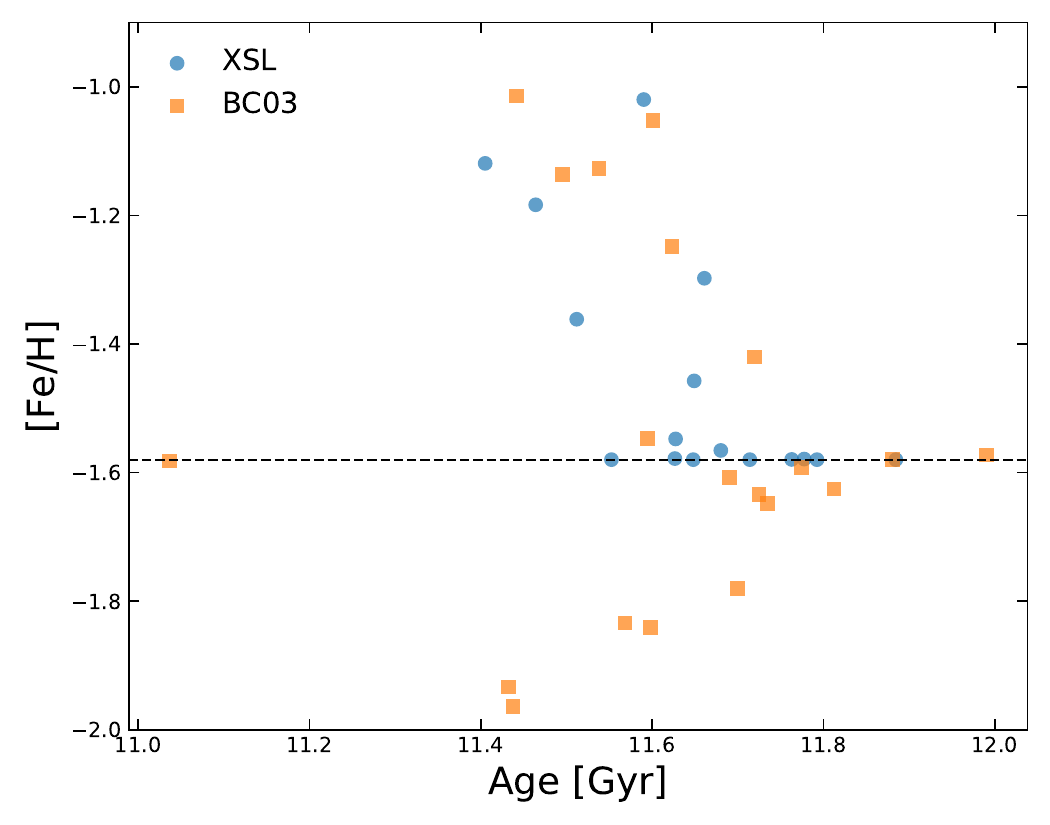}
    \caption{
        Age and metallicity estimates for GC candidates with
        $\mathrm{[Fe/H]}<-1$ dex. The dashed line indicates the lower
        metallicity limit of the XSL SSP models. The XSL fits do not
        preferentially produce younger ages for metal-poor GCs; instead, the
        BC03 fits tend to yield younger ages for objects in this metal-poor
        regime. This comparison therefore shows that the XSL metallicity floor
        does not artificially drive the ages of metal-poor GCs toward younger
        values.
    }
    \label{fig:bc03_xsl_age_feh}
\end{figure}

\begin{figure}[t]
    \centering
    \includegraphics[width=\linewidth, keepaspectratio]{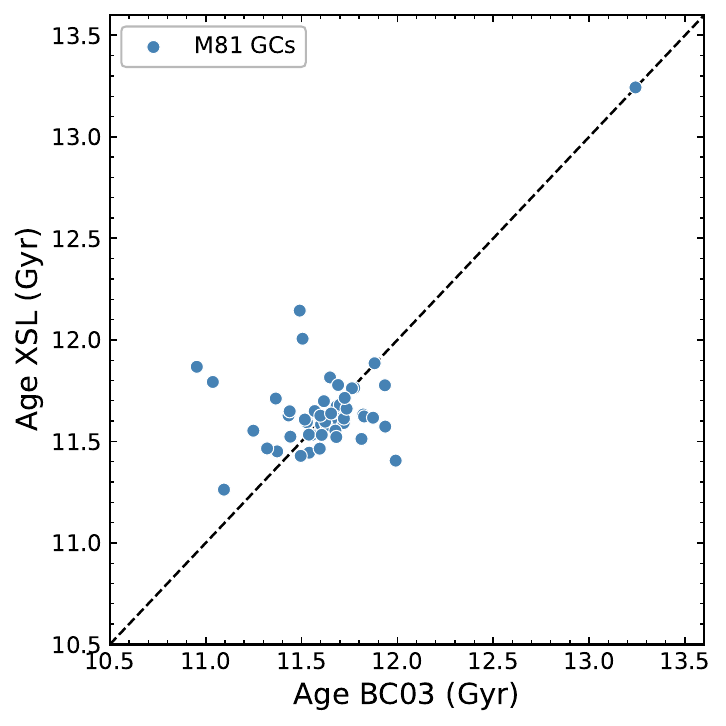}
    \caption{
        Comparison of estimated ages derived from SED fitting using the BC03 and XSL SSP model libraries for M81 GCs. The dashed line indicates the 1:1 relation. The two libraries yield broadly consistent ages, with most GCs clustering around 11–12 Gyr. The scatter about the 1:1 line shows no systematic offset, suggesting that the choice of SSP library does not introduce a significant bias in the recovered ages for this sample.
    }
    \label{fig:bc03_xsl_age}
\end{figure}

\begin{figure}[t]
    \centering
    \includegraphics[width=\textwidth, height=0.8\textheight, keepaspectratio]{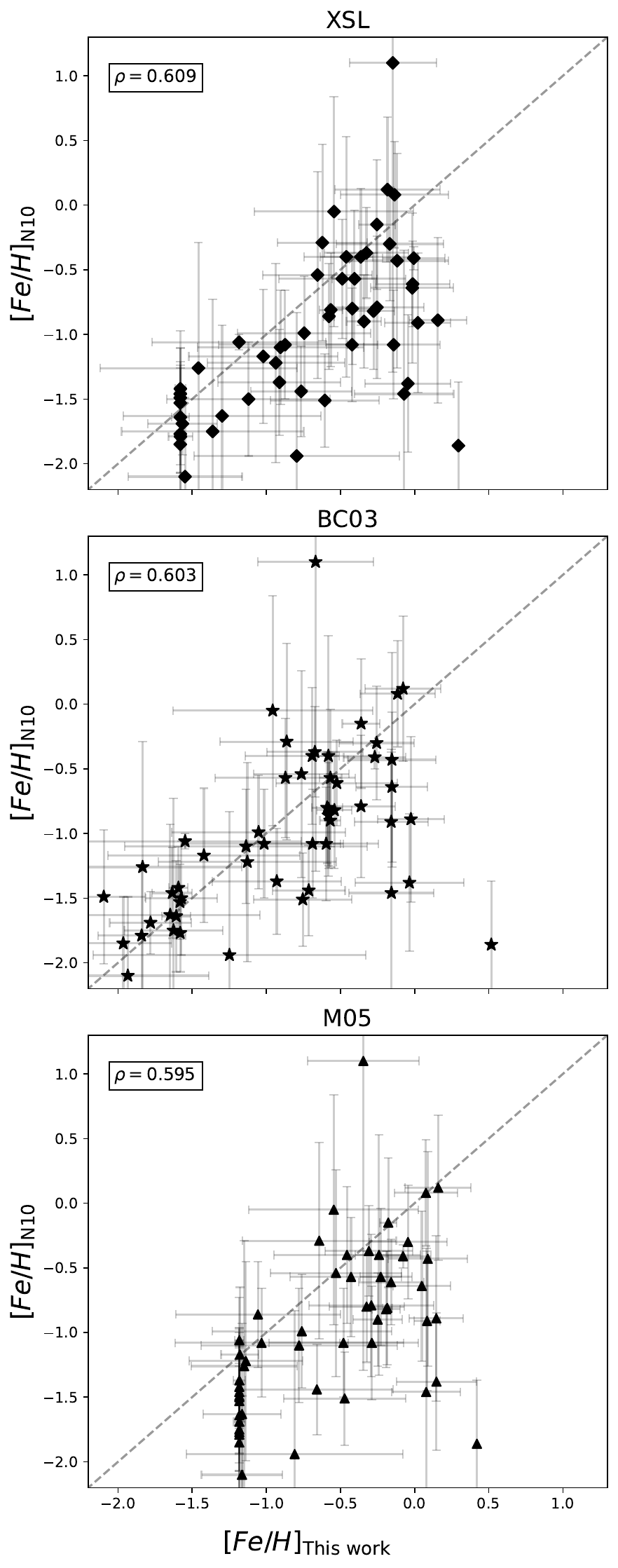}
    \caption{
        Metallicity comparison of three SSP models with spectroscopically
        determined values of 54 confirmed GCs in the M81 system. The middle
        panel shows that BC03 provides a broader metallicity range than XSL and
        M05. Nevertheless, the Spearman rank coefficients remain consistent
        across the three models ($\rho \simeq 0.6$), indicating that the
        photometric metallicity estimates retain a similar overall ranking with
        respect to the literature values, largely independent of the adopted
        SSP model.
    }
    \label{fig:ssp_models_feh}
\end{figure}

We tested whether our results depend on the adopted SSP model by re-running the analysis with BC03 and M05. Figure \ref{fig:bc03_xsl_age_feh} addresses whether the XSL metallicity floor drives metal-poor clusters to artificially young ages: using BC03, which extends to lower metallicities, metal-poor GCs are recovered as younger rather than older, so the floor does not bias our ages in that direction. 
Figure~\ref{fig:bc03_xsl_age} then directly addresses the possible age bias between the two libraries: the two sets of estimated ages are in good agreement, with no systematic offset about the 1:1 relation, confirming that the choice of SSP model does not significantly affect the recovered ages.
Figure \ref{fig:ssp_models_feh} compares photometric metallicities from all three models against spectroscopic values for the 54 confirmed GCs in the M81 system. The Spearman rank coefficients are consistent across the three ($\rho \simeq 0.6$), indicating that the metallicity ranking we recover is largely independent of the adopted model.

\clearpage

\section{Final Catalogue}
\label{appendixD}
\begin{deluxetable}{cccccccccc}[H]
\tablecaption{Final catalogue of GC candidates.\label{tab:cat_preview}}
\tablewidth{\linewidth}
\tabletypesize{\small}
\tablehead{
\colhead{\shortstack{ID \\ (1)}} &
\colhead{\shortstack{RA \\ (2)}} &
\colhead{\shortstack{Dec \\ (3)}} &
\colhead{\shortstack{Age \\ (4)}} &
\colhead{\shortstack{Age$_{\rm err}$ \\ (5)}} &
\colhead{\shortstack{[Fe/H] \\ (6)}} &
\colhead{\shortstack{[Fe/H]$_{\rm err}$ \\ (7)}} &
\colhead{\shortstack{$\chi^2$ \\ (8)}}
}
\startdata
PP1 & 149.48 & 68.82 & 11.74 & 1.21 & $-1.51$ & 0.47 & 1.05 \\
PP2 & 149.54 & 68.81 & 11.59 & 1.28 & $-0.71$ & 0.41 & 1.23 \\
PP3 & 150.10 & 68.93 & 11.71 & 1.22 & $-1.58$ & 0.00 & 0.55 \\
PP4 & 150.25 & 68.88 & 11.96 & 1.01 & $-0.27$ & 0.07 & 1.18 \\
PP5 & 150.29 & 68.89 & 11.74 & 1.22 & $-1.58$ & 0.02 & 0.55 \\
\vdots & \vdots & \vdots & \vdots & \vdots & \vdots & \vdots & \vdots \\
PP1139 & 186.47 & 44.12 & 9.68 & 3.65 & $-0.36$ & 0.47 & 0.37 \\
PP1140 & 186.95 & 44.20 & 8.92 & 4.47 & $-0.65$ & 1.08 & 0.38 \\
PP1141 & 186.21 & 44.42 & 8.88 & 4.50 & $-0.55$ & 0.90 & 0.37 \\
\enddata
\tablecomments{
(1) Unique identifier assigned to each GC candidate.
(2) and (3) Right Ascension and Declination of the candidate, in degrees.
(4) and (5) Age and its uncertainty, in Gyr.
(6) and (7) Metallicity [Fe/H] and its uncertainty.
(8) Reduced chi-squared ($\chi^2_{\rm red}$) of the best-fit solution.
}
\end{deluxetable}

\section{GCs ages and spatial distribution}
\label{appendixE}

\begin{figure*}[p]
    \centering

    \begin{subfigure}{\textwidth}
        \centering
        \includegraphics[width=0.5\linewidth, angle=90]{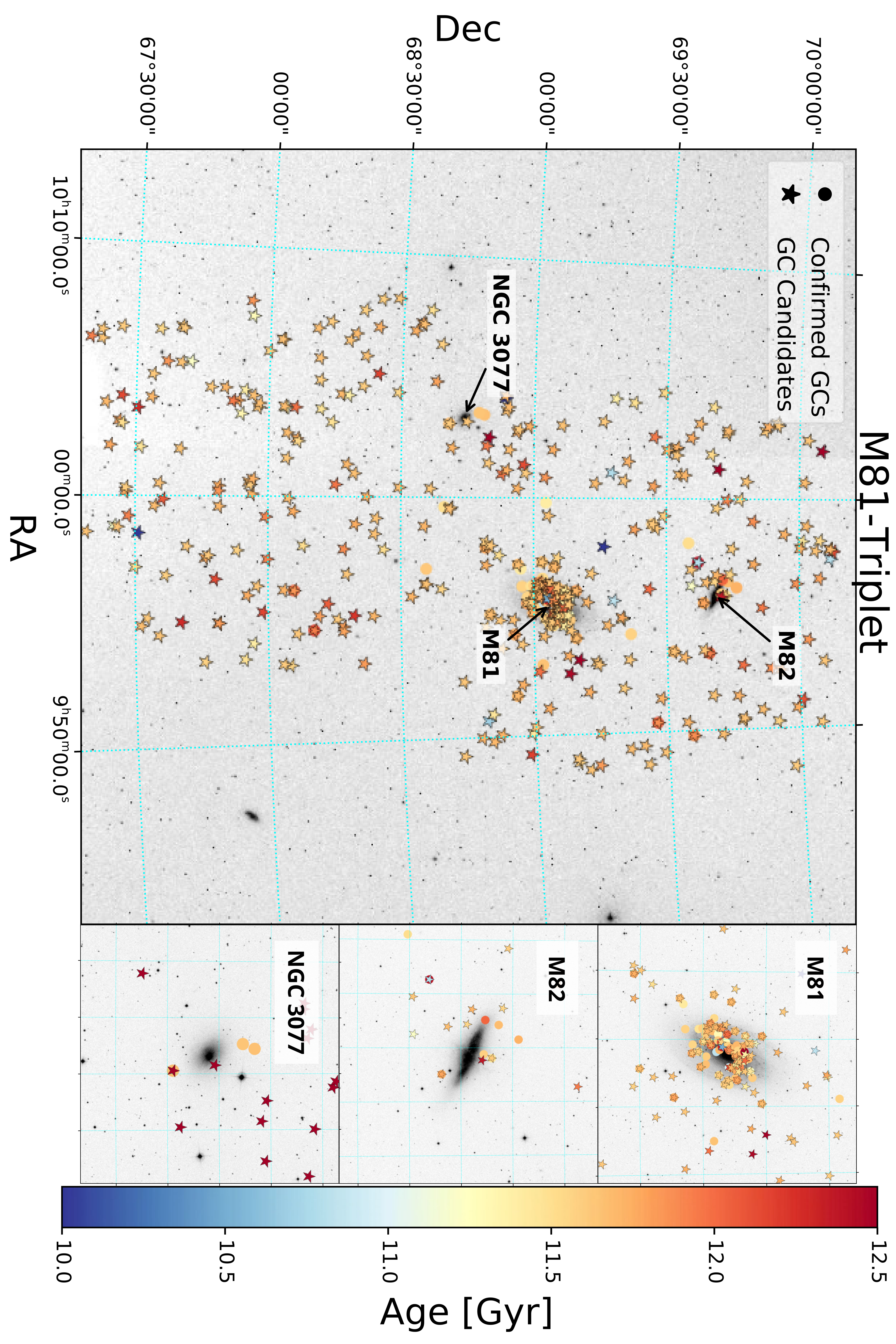}
    \end{subfigure}
    \hfill
    \begin{subfigure}{\textwidth}
        \centering
        \includegraphics[width=0.375\linewidth, angle=90]{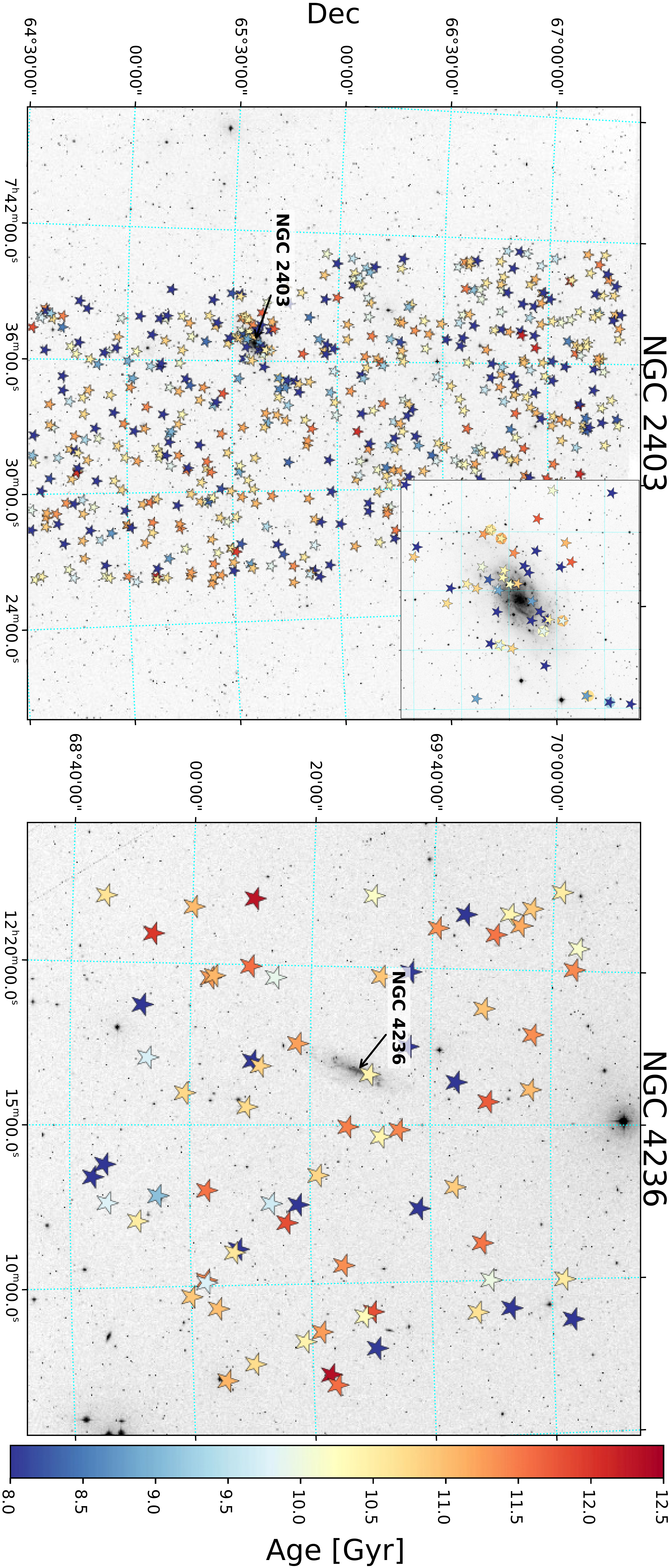}
    \end{subfigure}

    \vspace{1.5em}

    \begin{subfigure}{\textwidth}
        \centering
        \includegraphics[width=0.4\linewidth, angle=90]{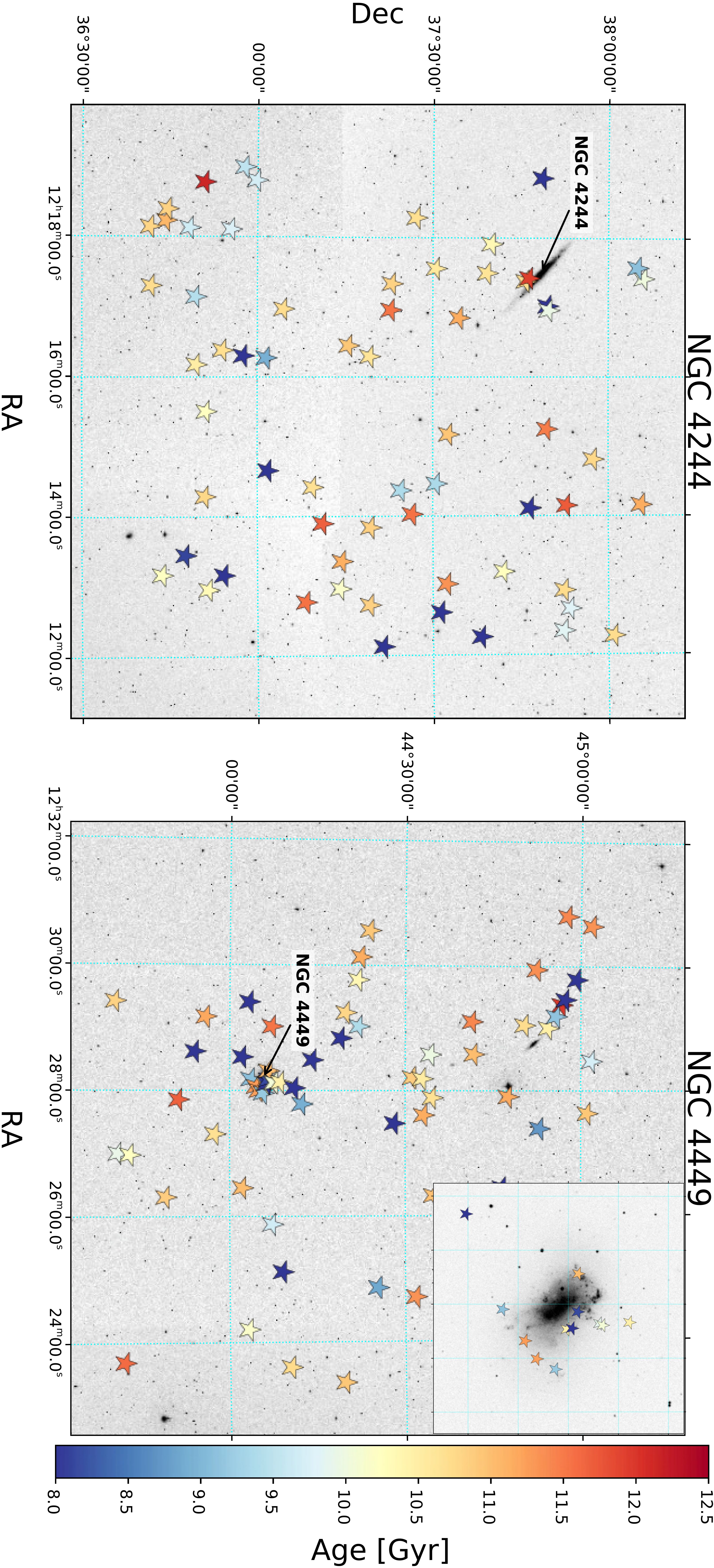}
    \end{subfigure}

    \caption{
        Same as~\figurename{~\ref{fig:mosaic_fields_DSS} but GCs are colored by age.}
    }
    \label{fig:mosaic_fields_DSS_age}
\end{figure*}

\clearpage
\bibliography{references}{}
\bibliographystyle{aasjournalv7}

\input{affiliations}

\end{document}

%% file: affiliations.tex
\footnotesize
\textsuperscript{1}{Departamento de Astronomia, Instituto de Física, Universidade Federal do Rio Grande do Sul (UFRGS), Porto Alegre, RS 90040-060, Brazil}

\textsuperscript{2}{Universidade de São Paulo, Instituto de Astronomia, Geofísica e Ciências Atmosféricas, 05508-090 São Paulo, Brazil}

\textsuperscript{3}{Facultad de Ciencias Astronómicas y Geofísicas de la Universidad Nacional de La Plata, and Instituto de Astrofísica de La Plata, Paseo del Bosque S/N,B1900FWA La Plata, Argentina}

\textsuperscript{4}{Consejo Nacional de Investigaciones Científicas y Técnicas, Godoy Cruz 2290, C1425FQB, Ciudad Autónoma de Buenos Aires, Argentina}

\textsuperscript{5}{Observatoire astronomique de Strasbourg, Université de Strasbourg, 11 rue de l'Université, 67000 Strasbourg, France}

\textsuperscript{6}{Departamento Acadêmico de Física, Universidade Tecnológica Federal do Paraná, Av. Sete de Setembro 3165, Curitiba, Brazil}

\textsuperscript{7}{Kapteyn Astronomical Institute, University of Groningen, Landleven 12, NL-9747 AD Groningen, the Netherlands}

\textsuperscript{8}{Centro de Estudios de Física del Cosmos de Aragón (CEFCA), 1 Plaza San Juan, 44001 Teruel, Spain}

\textsuperscript{9}{Centre for Astrophysics Research, University of Hertfordshire, College Lane, Hatfield, AL10 9AB, UK}

\textsuperscript{10}{Department of Physics \& Astronomy, University of North Carolina at Chapel Hill, NC 27599-3255, USA}

\textsuperscript{11}{Unidad Asociada CEFCA–IAA, CEFCA, Unidad Asociada al CSIC por el IAA y el IFCA, Plaza San Juan 1, 44001 Teruel, Spain}

\textsuperscript{12}{Instituto de Física de Cantabria (IFCA), CSIC-Univ. de Cantabria, Avda. los Castros, s/n, 39005 Santander, Spain}

\textsuperscript{13}{ARAID Foundation, Avda. de Ranillas, 1D, E-50018 Zaragoza, Spain}

\textsuperscript{14}{Donostia International Physics Centre (DIPC), Paseo Manuel de Lardizabal 4, 20018 Donostia-San Sebastián, Spain}

\textsuperscript{15}{IKERBASQUE, Basque Foundation for Science, 48013, Bilbao, Spain}

\textsuperscript{16}{Observatório Nacional - MCTI (ON), Rua Gal. José Cristino 77, São Cristóvão, 20921-400 Rio de Janeiro, Brazil}

\textsuperscript{17}{University of Michigan, Department of Astronomy, 1085 South University Ave., Ann Arbor, MI 48109, USA}

\textsuperscript{18}{University of Alabama, Department of Physics and Astronomy, Gallalee Hall, Tuscaloosa, AL 35401, USA}

\textsuperscript{19}{Instituto de Astrofísica de Canarias, La Laguna, 38205, Tenerife, Spain}

\textsuperscript{20}{Departamento de Astrofísica, Universidad de La Laguna, 38206, Tenerife, Spain}